\documentclass[11pt,a4paper]{article}

\usepackage[T1]{fontenc}
\usepackage{lmodern,mathtools,amssymb,amsthm,booktabs,microtype,xcolor}
\usepackage[left=25mm,right=25mm,top=23mm,bottom=22mm,headheight=14pt]{geometry}
\usepackage{fancyhdr,titlesec,tikz}
\newcommand{\Needspace}[1]{%
  \par\nobreak
  \vskip 0pt plus #1\relax
  \penalty-200
  \vskip 0pt plus -#1\relax}
\usetikzlibrary{positioning,arrows.meta}
\definecolor{ink}{HTML}{143449}
\definecolor{teal}{HTML}{006553}
\definecolor{mist}{HTML}{F3F7F6}
\definecolor{gold}{HTML}{934917}
\usepackage[unicode,colorlinks,linkcolor=teal,citecolor=teal,urlcolor=teal]{hyperref}
\hypersetup{bookmarksnumbered=true,bookmarksopen=true,bookmarksopenlevel=2,
 pdftitle={Programmable Polynomial Graphs. NP-Completeness of Andreev's Problem and VNP-Completeness of the Full-Length Nisan-Wigderson Family},
 pdfsubject={Complexity of polynomial graphs},
 pdfauthor={Alexey Dolotov and Dmitrii Gorev},
 pdfkeywords={Andreev, Nisan--Wigderson, computational complexity, finite fields, polynomial graphs, VNP, counting complexity}}
\makeatletter
\AddToHook{begindocument/end}{%
  \@ifundefined{Hy@theorem@makelinktarget}{}{%
    \renewcommand\Hy@theorem@makelinktarget[1]{%
      \AddToHookNext{cmd/thmhead/before}{%
        \let\Hy@tempa\@currentHref
        \MakeLinkTarget*{#1}%
        \global\let\@currentHref\Hy@tempa}}}}
\makeatother
\ifdefined\XeTeXversion
  \newcommand{\mathsymboltext}[2]{\mathrel{#2}}
\else
  \usepackage{accsupp}
  \newcommand{\mathsymboltext}[2]{\mathrel{\BeginAccSupp{method=hex,unicode,ActualText=#1}#2\EndAccSupp{}}}
\fi
\ifdefined\pdfglyphtounicode
  \begingroup
  \def\delimcode#1#2{\pdfglyphtounicode{#1big}{#2}\pdfglyphtounicode{#1Big}{#2}%
    \pdfglyphtounicode{#1bigg}{#2}\pdfglyphtounicode{#1Bigg}{#2}}
  \delimcode{parenleft}{0028}\delimcode{parenright}{0029}
  \delimcode{bracketleft}{005B}\delimcode{bracketright}{005D}
  \delimcode{braceleft}{007B}\delimcode{braceright}{007D}
  \delimcode{floorleft}{230A}\delimcode{floorright}{230B}
  \delimcode{ceilingleft}{2308}\delimcode{ceilingright}{2309}
  \delimcode{radical}{221A}
  \def\opcode#1#2{\pdfglyphtounicode{#1text}{#2}\pdfglyphtounicode{#1display}{#2}}
  \opcode{summation}{2211}\opcode{product}{220F}\opcode{logicaland}{22C0}
  \opcode{logicalor}{22C1}\opcode{union}{22C3}\opcode{intersection}{22C2}
  \endgroup
\fi
\let\printedneq\ne
\renewcommand{\ne}{\mathsymboltext{2260}{\printedneq}}
\let\printedmapsto\mapsto
\renewcommand{\mapsto}{\mathsymboltext{21A6}{\printedmapsto}}
\newcommand{\F}{\mathbb F}
\newcommand{\PP}{\mathbb P}
\newcommand{\Tr}{\operatorname{Tr}}
\newcommand{\J}{\mathcal J}
\newcommand{\eqset}{\mathcal E}
\newcommand{\neset}{\mathcal N}
\newcommand{\good}{\mathcal B}
\newcommand{\D}{D_{\mathrm J}}
\newcommand{\NW}{\mathrm{NW}}
\newcommand{\HC}{\mathrm{HC}}
\newcommand{\bit}{\{0,1\}}
\newcommand{\poly}{\operatorname{poly}}
\newtheorem{theorem}{Theorem}
\newtheorem{lemma}{Lemma}
\newtheorem{proposition}{Proposition}
\newtheorem{corollary}{Corollary}
\allowdisplaybreaks[1]
\newcommand{\preferbreak}{\par\nobreak
  \vskip 0pt plus .22\textheight\penalty-400
  \vskip 0pt plus -.22\textheight\nobreak}
\titleformat{\section}{\bfseries\Large}{\thesection}{.75em}{}
\titleformat{\subsection}{\bfseries\large}{\thesubsection}{.75em}{}
\titlespacing*{\section}{0pt}{15pt plus 4pt minus 3pt}{6pt}
\titlespacing*{\subsection}{0pt}{11pt plus 3pt minus 2pt}{4pt}
\titlespacing*{\paragraph}{0pt}{6pt plus 2pt minus 1pt}{.55em}
\ifdefined\XeTeXversion
  \DeclareMathSizes{9}{9.5}{7}{6}
  \AtBeginDocument{%
    \DeclareFontShape{T1}{lmr}{bx}{n}{<->ec-lmbx10}{}%
    \DeclareFontShape{T1}{lmr}{m}{n}{<-11>ec-lmr10<11->ec-lmr12}{}%
    \DeclareFontShape{T1}{lmr}{m}{it}{<->ec-lmri10}{}%
  }
\fi

\title{Programmable Polynomial Graphs\\[3pt]
  \large NP-Completeness of Andreev's Problem and\\
  VNP-Completeness of the Full-Length Nisan--Wigderson Family}
\author{\begin{tabular}[t]{@{}c@{\qquad}c@{}}
  Alexey Dolotov & Dmitrii Gorev\\[-2pt]
  \small Yandex &
\end{tabular}}
\date{21 December 2026\quad $\cdot$\quad
  \href{mailto:science@dolotov.com}{science@dolotov.com}}
\makeatletter
\renewcommand{\maketitle}{%
  \thispagestyle{plain}
  \begingroup\centering
  {\fontsize{21}{26}\selectfont\bfseries \@title\par}
  \vspace{7pt}{\large\@author\par}
  \vspace{2pt}{\small\@date\par}
  \endgroup\vspace{9pt}}
\makeatother
\renewenvironment{abstract}{\small
  \setlength{\leftskip}{4mm}\setlength{\rightskip}{4mm}
  \setlength{\parskip}{2pt}\setlength{\parindent}{1.1em}
  \noindent\textbf{Abstract.}\enspace\ignorespaces}{\par}

\newcommand{\paperpart}[1]{%
  \par\addvspace{13pt}\refstepcounter{part}%
  \addcontentsline{toc}{part}{Part \thepart. #1}%
  \fancyhead[R]{\footnotesize\itshape Part \thepart.\enspace #1}%
  \noindent{\Large\bfseries{\color{teal}Part \thepart}\enspace #1\par}%
  \nobreak\vspace{5pt}\nobreak\noindent\ignorespaces}

\begin{document}
\maketitle
\begin{abstract}
Given lists $S_x\subseteq\F_q$ for $x\in\F_q$, Andreev's problem asks whether
a polynomial $f$ of bounded degree satisfies $f(x)\in S_x$ for all $x$.
We resolve Johnson's 1986 question by proving NP-completeness under
deterministic many-one reductions at the strict degree bound
$\deg f<\tfrac12\sqrt{q/\log_2 q}$.
Counting such polynomials is $\#\mathrm P$-complete under deterministic
parsimonious reductions. Both results hold even over prime fields.

Given a Boolean circuit of size $s\ge2$ and any finite field of order
$q\ge Cs^2\log^3s$, we construct the lists deterministically in time
polynomial in $q$. We encode computations by graph colorings and use
the degree bound to force all local comparisons to come from a single
coloring. The fitting polynomials at this degree bound correspond
bijectively to the accepting inputs.

Each input bit has its own row. Weighting these rows gives one monomial
per accepting input. Using a directed Hamiltonian cycle verifier, we
obtain VNP-completeness of the full-length Nisan--Wigderson family
indexed by successive primes at the same bound, over every coefficient
field under nonuniform $p$-projections. This answers a question of Gupta and Saha.

One table can represent every circuit of size at most $s$ by varying only
designated switch rows. At Johnson's bound, suppose we may choose the field
and use one symbol per bit value at each data row. Fixing one trace bit per
switch achieves the optimal field size $\Theta(s^2\log s)$, matching the worst
case for separate tables. Fixing a whole field element per switch raises the
optimum to $\Theta(s^2\log^3s)$. For universal tables, both lower bounds
hold for data lists of any size.
\end{abstract}

\paperpart{One polynomial per accepting input}\label{opening}
Let $K=\F_q$. In row $x$ of a $K\times K$ table mark the columns in
$S_x\subseteq K$. A polynomial $f\in K[z]$ \emph{fits} if
$f(x)\in S_x$ for every $x$. Andreev's problem~\cite{andreev,ab}
asks whether one of degree at most $k$ fits. For $k<q$ this is
full-length Reed--Solomon list recovery with agreement everywhere~\cite{potukuchi}.

Over $\F_3$ let $k=1$ and $S_0=S_1=\{0,1\}$. Writing
$a=f(0)$ and $b=f(1)$ gives $f(z)=a+(b-a)z$ and $f(2)=-a-b$.
Thus $S_2=\{0,1\}$ tests equality and $S_2=\{2\}$ tests XOR.
\begin{center}
\begin{tikzpicture}[x=1cm,y=1cm,font=\small]
\foreach \offset/\what in {0/Equality,6.45/XOR}{
  \begin{scope}[xshift=\offset cm]
    \fill[mist] (0,0) rectangle (2.1,-.96);
    \fill[gold!8] (0,-.96) rectangle (2.1,-1.44);
    \draw[ink!34,line width=.35pt] (0,0) grid[xstep=.7cm,ystep=.48cm] (2.1,-1.44);
    \draw[ink!45,line width=.35pt] (0,0) rectangle (2.1,-1.44);
    \draw[gold!70,line width=.6pt] (0,-.96)--(2.1,-.96);
    \node[text=ink] at (1.05,.68) {$f(x)$};
    \node[text=ink] at (-.73,-.72) {$x$};
    \foreach \j in {0,1,2}{
      \node[text=ink] at (.35+.7*\j,.23) {$\j$};
      \node[text=ink,anchor=east] at (-.04,-.24-.48*\j) {$\j$};
    }
    \def\roundmark##1##2{\fill[teal] (##1,##2) circle[radius=2.65pt];}
    \def\lozenge##1##2{\fill[gold] (##1,##2) ++(0,.122)--++(.122,-.122)--++(-.122,-.122)--++(-.122,.122)--cycle;}
    \roundmark{.35}{-.24}\lozenge{1.05}{-.24}
    \ifdim\offset pt=0pt
      \roundmark{.35}{-.72}\lozenge{1.05}{-.72}
      \roundmark{.35}{-1.2}\lozenge{1.05}{-1.2}
      \def\leftpair{00}\def\rightpair{11}
    \else
      \lozenge{.35}{-.72}\roundmark{1.05}{-.72}
      \roundmark{1.59}{-1.2}\lozenge{1.91}{-1.2}
      \def\leftpair{01}\def\rightpair{10}
    \fi
    \node[anchor=west,text=ink,font=\sffamily\small\bfseries] at (2.38,-.24) {\what};
    \node[anchor=west] at (2.38,-.73) {Accepted inputs};
    \roundmark{2.57}{-1.2}\lozenge{3.62}{-1.2}
    \node[anchor=west] at (2.69,-1.2) {$\leftpair$};
    \node[anchor=west] at (3.74,-1.2) {$\rightpair$};
  \end{scope}
}
\end{tikzpicture}
\end{center}
\noindent
Each shape traces one fitting line. The XOR lines meet at $(2,2)$.
Row $2$ can see that the bits differ, yet cannot tell which bit is one.
The line remembers both. With degree two, even $00$ would pass XOR via $z(z-1)$.

D.~S. Johnson~\cite[\S2]{johnson} asked in 1986 whether the problem is
NP-complete at a particular degree bound and listed it again in
2005~\cite[Table~I and \S3]{johnson05}. We use binary logarithms and
write the strict degree bound as the integer cap
\[
       \D(q)=\max\{d\in\mathbb Z_{\ge0}:4d^2\log_2 q<q\}.
\]
Our example exceeds $\D(3)=0$. Over $\F_{27}$ the same three rows,
with all other entries allowed, work at the cutoff $\D(27)=1$.
The only lines passing XOR are still $z$ and $1-z$.

The two lines record the two accepting inputs. Part~\ref{opening} gives one polynomial per
accepting input of any circuit, with a row reading each bit. In Part~\ref{part:cost}
(p.~\pageref{part:cost}) we use rows like row~2 as \emph{switches} to select the circuit itself.
\preferbreak
\section{A table for a Boolean circuit}\label{sec:first}
Take $0\le k<q$. The input gives a $q\times q$ bit matrix and a field specified
by a prime and a monic irreducible polynomial over its prime field. Size counts
inputs and gates of fan-in at most two with arbitrary Boolean functions.
All logarithms are binary. At a \emph{data row} two disjoint lists labeled $0,1$
partition the allowed symbols. The label of the chosen symbol gives the bit.
\begin{theorem}[Representation over a prescribed field]\label{single}
Let $\mathcal C$ have $n$ inputs and size at most $s$, where $s\ge2$.
Over any given field $K$ of size $q$, suppose
\[
                 Cs\log q\le\min\{k,\sqrt q\},\qquad k\le q/3
\]
for a sufficiently large absolute $C$.
There is a table with one fitting polynomial of degree at most $k$
per accepting input of $\mathcal C$ and no others. Distinct data rows
read the $n$ bits by disjoint labeled lists. Construction and both
maps take deterministic time polynomial in $q$.
\end{theorem}

For $\D(q)\le k\le q/3$, it suffices to have $q\ge C's^2\log^3s$.
As $\D(q)\ge\tfrac12\sqrt{q/\log q}-1$, it suffices that $q/\log^3q$ exceed a large
multiple of $s^2$. The ratio increases from the stated threshold for large $C'$.

\paragraph{The difficulty is locality.}
Once we interpolate $k+1$ wire values, every other row depends on all of them.
A gate needs at most two. We turn the circuit into comparisons of colors in
$\{0,1,2\}$, one comparison per row.
\[
 \text{accepting inputs}
 \xleftrightarrow{\text{Lemma~\ref{logic}}}
 \text{passing colorings}
 \xleftrightarrow{\text{Lemma~\ref{graph}}}
 \text{fitting polynomials}.
\]
The orbits of two permutations of the projective line form the two vertex sets.
Address $x$ joins its two orbits, and row $x$ tests whether their colors agree.
Equality along trees copies colors. Comparison with a fixed zero reads a bit.
Placement takes $O(s\log q)$ rows.

\paragraph{What the comparison loses.}
In $0\to1\gets b$, pin the first two colors and require inequality on both edges.
Both $b=0$ and $b=2$ pass. The comparisons give the same answers, yet the
two colorings must give distinct fitting polynomials.
Subtracting tail from head in $\F_3$ gives $(1,1)$ and $(1,-1)$.
On a connected graph the signed differences recover all colors from one pinned color.

\paragraph{Recovering all signs at once.}
Take $q\equiv1\bmod3$ in characteristic at least five.
The graph fixes a product $W$ of distinct irreducible cubics.
A coloring distributes the two copies of each cubic in $W^2$ between
$P_+$ and $P_-$. We store only $Z=P_++P_-$.
At a comparison row $x$, the normalized values $P_\pm(x)/W(x)$
are inverses. Their sum determines the unordered pair.
For a generator $g$ of $K^\times$, the value $P_+(x)/W(x)=g^j$ encodes the difference $j\bmod3$.
Inversion negates this difference. The colors agree exactly when both values are cubes.

Divide a fitting $f$ by its forced linear factors to get $Z$ (Lemma~\ref{padding}). Now
$\deg Z,\deg W\le\sqrt q/200$. On at least $q-k\ge2q/3$ rows we require
$Z(x)/W(x)=a+a^{-1}$ for some $a\in K^\times$. There the discriminant
$Z^2-4W^2$ equals $W(x)^2(a-a^{-1})^2$. At the pinned edge we prescribe the sum
for a noncube $a$, so $a\ne\pm1$. Thus the discriminant has at most $\sqrt q/100$
zeros. Lemma~\ref{scalar} forces it to be a square in $K[X]$. The pinned difference
orders the roots of $Y^2-ZY+W^2$ once for the whole graph. In \S\ref{recover} we choose the
cubics so their exponents in $P_+/W$ (each $-1,0$ or $1$) and the pinned difference
give edge differences with signed sum zero around each cycle. Thus color recovery is path independent.

For $p\ge5$ and $q\equiv-1\bmod3$ the roots may require a quadratic
extension. In characteristics two and three we encode differences linearly.

\begin{center}
\begin{tabular}{@{}ll@{}}
\toprule
Topic & Where to read\\
\midrule
Decision, counting and projections & Theorem~\ref{single} $\longrightarrow$ \S\ref{applications}\\
Placing the comparisons & \S\ref{comparison} and \S\ref{encoding} through Lemma~\ref{fibers} (pp.~\pageref{comparison}--\pageref{fibers})\\
$p\ge5$, including prime fields & \S\ref{recover} (roots), \S\ref{proof:power} (power test), \S\ref{completion}\\
$p=2,3$ & \S\ref{sec:trace} (linear tests), \S\ref{app:estimate} (trace), \S\ref{completion}\\
Fixed $p$, suitable extensions & Lemma~\ref{padding} and Appendix~\ref{grids} through \S\ref{grid}\\
\bottomrule
\end{tabular}
\end{center}
For fixed characteristic, Lemma~\ref{padding} and the grid in Appendix~\ref{grids}
give an independent proof of Corollaries~\ref{cor:decision} and~\ref{cor:vnp} on suitable extensions.
A grid row holds a bit, a column holds a gate record and their intersection
checks consistency. This requires a proper subfield.

\section{Decision, counting and projections}\label{applications}
At $k=q-1$ interpolation gives exactly $\prod_x|S_x|$ fitting
polynomials. At $k=\D(q)$ the number can encode the accepting
computations of any polynomial-time verifier.
\begin{corollary}[Decision and counting]\label{cor:decision}
Let $0\le k(q)<q$ be computable in $\poly(q)$ time, with
$\D(q)\le k(q)\le q/3$ for all large $q$. For explicit tables, existence is NP-complete
under deterministic many-one reductions and counting is $\#\mathrm P$-complete
under deterministic parsimonious reductions. Either primes or powers of a
fixed prime suffice. Both conclusions still hold if every list contains
zero and we ask only about nonzero fitting polynomials.
\end{corollary}
\begin{proof}
Hardwire an instance into a polynomial-size Boolean verifier. Record
one bit per binary choice of the nondeterministic machine and require
zeros at unused positions up to its time bound. Each accepting
computation then gives exactly one accepted input.

For verifier size $s$ take the first prime, or first power of the
fixed prime $p$, above $A(s+2)^2\lceil\log_2(s+2)\rceil^3$.
Choose the integer $A$ large enough for Theorem~\ref{single} and the
threshold for $k(q)$. The resulting $q$ is at most twice this bound
for primes (Bertrand's postulate) and at most $p$ times it for powers. Trial division
and enumeration of monic polynomials with irreducibility testing
suffice in time $\poly(q)$. Compute $k(q)$ and construct the table.

For membership check the matrix length against $q^2$, stopping the
field size computation if it exceeds the input length. Validate the
field presentation. Guess $k(q)+1$ coefficients in canonical coordinates,
allowing leading zeros, and check every row. The exact test for
$d\le\D(q)$ is $q^{4d^2}<2^q$ for $0\le d<q$.

For the nonzero variant give the verifier an extra bit $b$. Accept
$(b,w)$ if it is all zero or if $b=1$ and the original verifier accepts
$w$. Compute the polynomial $f_0$ of the extra all-zero input.
Replacing $S_x$ by $S_x-f_0(x)$ sends $f$ to $f-f_0$ and only the
extra solution to zero. For membership exclude the zero vector.
\end{proof}

\subsection{The full-length Nisan--Wigderson polynomial}\label{weights}
Give each cell $(x,y)$ a variable $X_{x,y}$. The full-length
Nisan--Wigderson polynomial \cite{kss,bds} is
\begin{equation}\label{eq:nw}
 \NW_{q,k}(X)=\sum_{\substack{f\in K[z]\\\deg f\le k}}\ \prod_{x\in K} X_{x,f(x)}
 \qquad (0\le k<q).
\end{equation}
Every field element supplies a row. Since $k<q$, distinct polynomials
give distinct monomials. The coefficient field is independent of $K$.

A \emph{projection} replaces each variable by a variable or a scalar.
A \emph{$p$-projection} of families allows this choice and the source index
to be nonuniform, with source index polynomially bounded in the target index.
In the table of Theorem~\ref{single} put $Y_{i,b}$ on every cell labeled $b$ at data row $i$,
one on other allowed cells and zero elsewhere. Each surviving graph contributes
one variable per input bit. The bijection gives coefficient one in every characteristic.
\begin{equation}\label{eq:identity}
  \NW_{q,k}(X(Y))=W_{\mathcal C}(Y)
  =\sum_{b\in\bit^n:\,\mathcal C(b)=1}\prod_{i=1}^{n}Y_{i,b_i}.
\end{equation}

The XOR table over $\F_{27}$ gives $Y_{1,0}Y_{2,1}+Y_{1,1}Y_{2,0}$.
Over a coefficient field of characteristic two the monomials remain distinct
although setting all four variables to one gives zero. Allowing both settings of row~2 and weighting them separately records whether equality or XOR accepted the input. Section~\ref{sec:joint} does this for all programs.

A bijection alone may hide a bit. Now let the indexing field $K$ have
characteristic two. Label all polynomials of degree at most $k$, $1\le k<q$,
by their coefficient bits. For any $x$, adding $c(z-x)$ preserves $f(x)$
while changing the linear coefficient by any $c\in K$. No row determines
a bit of that coefficient. Appendix~\ref{discussion} gives an example where every labeling fails.

\subsection{VNP-completeness}
Gupta and Saha \cite[\S7, Question~1]{gupta} asked whether a suitable
choice of degree makes the family indexed by primes VNP-complete.
See also \cite[\S1, Q4]{wact} and \cite[p.~90:2, n.~3]{dewan}.
For prime $q$, our $k$ agrees with \cite[Definition~7]{gupta} and gives parameters
$(q,q,k+1)$ under the strict degree convention of \cite[Eq.~(1)]{bds}.
Both $k=\D(q)$ and $k=\lceil\sqrt q\rceil$ work.

\begin{corollary}[VNP-completeness]\label{cor:vnp}
Suppose $0\le k(q)<q$ and $\D(q)\le k(q)\le q/3$ for all large $q$.
Then $\NW_{q,k(q)}$ is VNP-complete over every coefficient field
under nonuniform $p$-projections. Index the family by successive primes
$q\ge3$, or by $t\ge3$ with $q$ the least power of a fixed prime $p$
satisfying $q\ge t$.
\end{corollary}
\begin{proof}
The directed Hamiltonian cycle family is VNP-complete over every field~\cite{valiant}.
For $m\ge2$ check that the arc bits give each vertex one incoming and
one outgoing arc. Starting at vertex one, follow the resulting permutation.
Its first return takes exactly $m$ steps if and only if there is a single
cycle. This test has polynomial size. In \eqref{eq:identity} put
$Y_{e,0}=1$, $Y_{e,1}=X_e$. Each cycle has one incidence vector, giving
\[
 \HC_m(X)=\sum_{\text{directed Hamiltonian cycles }C}\prod_{e\in C}X_e.
\]
Use the field-size bound after Theorem~\ref{single}, so $q=m^{O(1)}$.
The source index is the position of $q$ among primes starting at three,
or $t=q$ in the fixed-characteristic case. We choose the index nonuniformly. The family fixes $k(q)$.

For membership in VNP, $q$ is polynomial in the index since the $i$th
prime is $O(i\log(2i))$ and $t\le q<pt$ in the second indexing.
Hardwire $k(q)$ and the field presentation. A polynomial-size Boolean
circuit checks the coefficient encoding and computes all bits $[f(x)=y]$.
Sum over coefficient bits and gate values, multiplying
$\prod_x\sum_y X_{x,y}[f(x)=y]$ by the validity bit and a consistency
indicator per gate. Each indicator sums products of bits and complements
over legal tuples. Each has degree at most three. Size and degree are
polynomial. Each valid coefficient vector has exactly one consistent
transcript, so its monomial occurs once in this VNP sum.
\end{proof}

Gupta and Saha's affine projection~\cite[Observation~B.2]{guptaLong}
uses a prime $q$ at least the number of listed monomials, with $q-k$
at least the target degree. Listing $\HC_m$ directly gives $(m-1)!$
monomials. Testing incidence vectors instead gives $q=m^{O(1)}$.
At Johnson's cutoff, with a choice of field, one row can weight the arc
between two consecutive vertices, giving $q=m^{2+o(1)}$ (Appendix~\ref{sec:directHC}).
Appendix~\ref{sec:range} extends the degree range, using nonuniform row
selection for prime $q$ at $k=q-\lceil q^{1/3}\rceil$.

On zero--one tables, \eqref{eq:nw} counts fitting polynomials in the
coefficient field. For $k$ as in Corollary~\ref{cor:decision}, testing for
zero in characteristic zero is therefore coNP-complete. In fixed positive
characteristic $\ell$, testing for a nonzero value is
$\mathrm{Mod}_{\ell}\mathrm P$-complete. This addresses
\cite[\S7, Question~2]{gupta} in this range. Bogdanov and Safra
\cite[\S4.1]{bs} discuss certificates of emptiness for a related problem
in which the set of addresses may be smaller than the field.

\paragraph{Earlier reductions.}
For even $q$, Jukna~\cite[\S5]{jukna} notes NP-completeness for the
monotone function whose minterms are graphs of polynomials of degree at
most $q/2-1$. At Johnson's bound the rate $(k+1)/q$ tends to zero,
so hardness at rate $1/2$ leaves this case open.
In their reduction to PolyAgree, Goldreich, Rubinfeld and Sudan~\cite[Theorem~6.1]{grs}
force a choice at each of $d+2$ addresses. Their field variant allows a
binary-encoded prime of exponential size, hence an exponential full table.
Reed--Solomon decoding seeks agreement with one word at many
coordinates~\cite{gv,ggg,wz}. Here every coordinate has its own list and all must be satisfied.

\Needspace{13\baselineskip}

\section{From gates to pairs of colors}\label{comparison}
A \emph{comparison graph} is a connected loopless multigraph colored
with $0,1,2$. Pin the ends of one edge, the \emph{anchor}, to $0$ and $1$.
On each other edge independently allow any subset of the outcomes
\emph{equal} and \emph{different}.

\begin{lemma}[From circuits to colorings]\label{logic}
A circuit of size $s$ has a comparison graph with $O(s)$ vertices and
edges whose passing colorings correspond bijectively to its accepting
inputs. Each input has its own edge allowing both outcomes, with equality
reading $0$ and inequality reading $1$. Construction and both maps take
deterministic polynomial time.
\end{lemma}
\begin{proof}
An inequality to each pin forces a third reference of color $2$.
Inequality to a reference excludes its color. Convert the circuit
to NAND and constants at constant cost per gate. Give each input and
gate a bit vertex (exclude $2$) shared by all uses. Compare each input
with reference $0$, fix constants by equality, and require output $1$.

For $z=\operatorname{NAND}(x,y)$ take fresh $a\in\{0,1\}$, $b\in\{1,2\}$,
$c\in\{0,2\}$ and unrestricted $d$. Drawn edges require inequality.
\begin{center}
\begin{minipage}{.38\linewidth}
\centering
\begin{tikzpicture}[x=1.3cm,y=1cm,
 every node/.style={circle,draw=teal,thick,fill=mist,minimum size=6.9mm,inner sep=0pt},
 wire/.style={rectangle,rounded corners=1pt,draw=gold,fill=white}]
\node[wire] (y) at (0,0) {$y$};
\node (c) at (0,1.35) {$c$};
\node (b) at (1,.675) {$b$};
\node (a) at (2,1.35) {$a$};
\node (d) at (2,0) {$d$};
\node[wire] (z) at (3,1.35) {$z$};
\node[wire] (x) at (3,0) {$x$};
\draw[ink,thick] (y)--(c)--(b)--(y) (b)--(a)--(d)--(b) (z)--(a) (d)--(x);
\end{tikzpicture}
\end{minipage}\hfill
\begin{minipage}{.60\linewidth}
If $y=0$, triangle $ybc$ forces $(b,c)=(1,2)$ and triangle $abd$
forces $(a,d)=(0,2)$. If $y=1$, then $(b,c)=(2,0)$ and $a,d$
are opposite bits. Since $d\ne x$, we get $a=x$.
Thus $a=xy$ in both cases. Since $z\ne a$, the only possible
output is $z=1-xy$, and the extension is unique.
\end{minipage}
\end{center}
Even $x=y$ creates no loop. Every vertex connects to the references.
Evaluation in order fixes all colors, including those at unused gates.
\end{proof}

\begin{lemma}[One row per comparison]\label{graph}
Let $N$ count the vertices and edges of a comparison graph. For an
absolute $C$ and any given field $K=\F_q$ the bounds
\[
             CN\log_2 q\le\min\{k,\sqrt q\},\qquad k\le q/3
\]
suffice for a table with a distinct row for each non-anchor edge
and disjoint lists for its two outcomes. Take the union of the lists
for the allowed outcomes. For every choice of tests, the fitting
polynomials of degree at most $k$ correspond bijectively to the
passing colorings, and each edge row reports the actual outcome.
The table and both maps take deterministic time $\poly(q,N)$.
\end{lemma}

On $0\to1\gets b$, adding an outer edge and requiring inequality there leaves only $b=2$.
Lemma~\ref{route} places the edges, and \S\ref{encoding} encodes the colors.
\subsection{Rows as edges between orbits}\label{arrays}
For $q=p^h$, $c\in K^\times$ take two permutations of $\PP^1(K)$,
\[
 A(x)=1/(1-x),\qquad D(x)=c-c^2/x=cA^2(x/c).
\]
Both have order three since $A^2(x)=1-1/x$. Draw $x$ from its $A$-orbit to its
$D$-orbit. Equality along trees copies colors. The original two-edge path
needs no copies. For $q=31$, $c=2$, addresses $3,27$ lie in the same
$D$-orbit $\{3,11,27\}$ and distinct $A$-orbits, giving $0\xrightarrow{3}1\xleftarrow{27}b$.
\begin{center}
\begin{tikzpicture}[x=1.2cm,y=1cm,font=\small]
\fill[mist,rounded corners] (-.45,-.94) rectangle (3.45,.94);
\fill[mist,rounded corners] (4.55,-.94) rectangle (8.45,.94);
\draw[teal,thick] (0,.58)--(1,0)--(0,-.58) (1,0)--(3,0)
                  (8,.58)--(7,0)--(8,-.58) (7,0)--(5,0);
\draw[gold,very thick] (3,0)--(5,0);
\foreach \x/\y in {0/.58,0/-.58,1/0,2/0,6/0,7/0,8/.58,8/-.58}
  \filldraw[fill=white,draw=teal,thick] (\x,\y) circle (3.1pt);
\foreach \x/\t in {3/L,5/R} {
\node[draw=gold,thick,fill=white,circle,inner sep=3pt] at (\x,0) {$\t$};}
\node[teal] at (1.5,-1.28) {copy color $\alpha$};
\node[teal] at (6.5,-1.28) {copy color $\beta$};
\node[gold] at (4,.34) {$x$};
\node[gold] at (4,-1.28) {compare at $x$};
\end{tikzpicture}
\end{center}
Lemma~\ref{route} (p.~\pageref{route}) places all comparisons using $O(N\log q)$ addresses.
\subsection{Routing comparisons through an orbit graph}\label{sec:route}
Give each edge $u$--$v$ private nodes $i,j$ and route $u$--$i$, $i$--$j$, $j$--$v$.
Only segments sharing a node after subdivision may touch. This leaves disjoint middle
segments for comparisons, even for parallel edges.
Following a word in $A,D$ or their inverses gives a \emph{route}
of addresses. Consecutive edges share an orbit, so their union is
connected. For example $x,A(x),D(A(x))=c^2x+c-c^2$ can form this path.
\begin{center}
\begin{tikzpicture}[x=5.8cm,y=1.7cm,thick,font=\small]
\foreach \y/\l/\r in {1/{x}/{x},0/{D(A(x))}/{A(x)}}{
\node[draw=teal,fill=mist,rounded corners=5pt] (a\y) at (0,\y) {$[\l]_A$};
\node[draw=teal,fill=mist] (d\y) at (1,\y) {$[\r]_D$};}
\draw[teal,-{Stealth[length=2.2mm]}] (d1)--node[above]{$x$}(a1);
\draw[teal,-{Stealth[length=2.2mm]}] (a0)--node[below]{$D(A(x))$}(d0);
\draw[gold] (a1)--node[above right,inner sep=1pt]{$A(x)$}(d0);
\end{tikzpicture}
\end{center}
Equality along the arrows copies the two colors to the comparison at
$A(x)$. To get enough routes we first produce short words, then
bound how many routes visit any one address.

\begin{lemma}[Short words]\label{group}
For large $q$ we can choose $c$ and obtain $q$ distinct maps given by
words of length $O(\log q)$ in $A,D$ in deterministic time $\poly(q)$.
\end{lemma}
\begin{proof}
Set $u=1/c$. In homogeneous coordinates $T=AD$ (apply $D$ first) acts by
\[
 T(P,Q)=(u^2P,Q+(u^2-u)P),\qquad A(P,Q)=(Q,Q-P).
\]
Treat $u$ as an indeterminate. From $(0,1)$ read bits using $T$ for
zero and $AT$ for one. At $u=0$ these moves give $(0,1)$ and $(1,1)$
whenever $Q(0)=1$. This condition persists, so the image of zero
reveals the last bit. Undoing the move over $K(u)$ recovers any
string of known length.

Take $q$ distinct strings of length $\ell=\lceil\log_2q\rceil$.
The determinant of any two final pairs is nonzero of degree at most
$4\ell$. Exclude $u=0$ and all $u^{2i}=1$ for $1\le i<16\ell$,
losing $O(\ell^2)$ parameters and ensuring $c^6\ne1$.
At least $q/2$ remain. Averaging over them, the expected number of
ordered collisions of images, including the diagonal, is at most
$q+8(q-1)\ell\le9q\ell$. For some $u$ at least $q/(9\ell)$ images
remain distinct by Cauchy--Schwarz.

Keep one string per image. Prepend $i$ zeros for $0\le i<16\ell$.
This preserves the image of zero since $T$ fixes zero, but gives
distinct maps since $T^i$ is triangular with diagonal $u^{2i},1$.
We obtain at least $16q/9$ maps of length at most $35\ell$.
Enumerate parameters and strings to find them.
\end{proof}

\begin{lemma}[A table of routes]\label{meet}
Write $L$ for the maximum word length in Lemma~\ref{group}. There
is a set $S$ of $\lceil(q+1)/6\rceil$ addresses with a route of
length at most $2L$ for every ordered pair in $S$. Each address occurs
on at most $24q(L+1)$ routes. The table takes deterministic time $\poly(q)$.
\end{lemma}
\begin{proof}
Put $n=q+1$. Let $C_{xz}$ count the words sending $x$ to $z$ and
$R_x=\{z:C_{xz}>0\}$. Two distinct maps agree at most twice, so by Cauchy--Schwarz
\[
 \sum_{x,z}C_{xz}^2\le nq+2q(q-1)<3q^2,\qquad
 \sum_x|R_x|\ge\frac{(nq)^2}{\sum_{x,z}C_{xz}^2}>n^2/3.
\]
Route $x$ to $y$ through one of their $d_{xy}=|R_x\cap R_y|$ common images.
For $t\in R_x$ put $h(x,t)=\sum_{y:\,t\in R_y}1/d_{xy}$.
Each pair with $d_{xy}>0$ contributes one in total.
Hence at most $n^2/6$ incidences have weight above six. More than
$n^2/6$ remain, so for some $t$ we can take $\lceil n/6\rceil$
starts $x$ with $h(x,t)\le6$ as $S$. They share $t$, and
$\sum_{y\in S}1/d_{xy}\le6$ for each $x\in S$.
Since $d_{xy}\le q$, scaling by $q!$ gives integer weights of $O(q\log q)$ bits.

Process $S^2$ in nondecreasing order of $d_{xy}$. Choose a common
image used fewer than twelve times with first endpoint $x$ and fewer
than twelve times with last endpoint $y$. Indeed, fewer than $6d_{xy}$
earlier pairs start at $x$. Together with the current pair they each
contribute at least $1/d_{xy}$ to the sum bounded by six. Thus $x$ rules out
fewer than $d_{xy}/2$ images, and so does $y$ by symmetry.

Follow a fixed word from each end to the chosen image, reversing the
second route. Given a visited address, the word and visit position
on either half determine its starting endpoint by inversion and hence
the image. At most twelve opposite endpoints remain. Counting both
halves gives the bound $2q(L+1)\cdot12$.
\end{proof}

\begin{lemma}[Routing comparisons]\label{route}
If $CN\log_2 q\le\sqrt q$ for a sufficiently large absolute $C$,
a connected loopless multigraph of size $N$ with at least one edge
can be placed in the orbit graph for a suitable $c\in K^\times$ with
$c^6\ne1$, in deterministic time $\poly(q)$. The placement uses
$O(N\log q)$ addresses, avoiding fixed points and both orbits of infinity.
Each original vertex has a separate tree of copies and each original
edge has its own edge between the two corresponding trees.
These comparison edges have pairwise disjoint endpoints.
\end{lemma}
\begin{proof}
Use the subdivision above and $c$ from Lemma~\ref{group}.
Index the $O(N)$ nodes by distinct elements of $K$. Fix a surjection
$\sigma:K\to S$ with fibers of size at most six.
Label node $i$ by $\sigma(g(i))$ for a uniformly chosen polynomial
$g$ of degree at most three. Route each segment between its labels
by Lemma~\ref{meet}. Any four distinct nodes get independent labels
by interpolation. Each label has probability at most $6/q$.

For a fixed segment the probability of visiting any specified
address is at most
\[
            24q(L+1)(6/q)^2=O(L/q).
\]
This handles all $O(1)$ forbidden addresses. For two segments with
no common node, expose the first route. Its $O(L)$ orbit vertices
touch $O(L)$ addresses by degree three. The second route is still
independent, so the probability of a shared vertex is $O(L^2/q)$.
Thus the total failure probability is $O((NL+N^2L^2)/q)<1$ for
large $C$. Enumerate the $q^4$ polynomials to find a good choice.

All end segments at $u$ contain its labeled edge and form one
connected region. Different regions are disjoint, since even for
parallel edges their end segments share no node across regions.
Each middle segment meets its two regions and no others. Inside it
take a shortest path between the regions. The interior meets neither.
Reserve any one edge for comparison and add the two tails to the
respective regions. Different middle segments have no common
vertex, so the test edges have disjoint endpoints and the enlarged
regions remain disjoint. Keep a spanning tree per region.
We used $O(N)$ routes of length $O(\log q)$.
\end{proof}

\section{Encoding all comparisons in one polynomial}\label{encoding}
Let $T$ be the $m=O(N\log q)$ addresses from Lemma~\ref{route} and $e\in T$ the anchor.
The encoding only needs a connected graph on three-point orbits away from
infinity, so the two comparisons in our examples may share an endpoint.
Write $l(x),r(x)$ for the endpoint colors, with $l(e)=l_0,r(e)=r_0$ equal to $0,1$
in some order. Each used orbit fills a fiber of a cubic map.
\paragraph{Signed differences.}
Over any prime field let $V$ consist of all arrays
$\delta(x)=r(x)-l(x)$ on $T$ before tests or pins. Thus $V$ is
the sum of the spaces constant on left and on right orbits
(the summands $-l$ and $r$), and contains $\mathbf1$.
Use $V^u$ for vector labels.

For $\delta\in V$, start at the zero pin and follow a spanning tree,
adding $\delta(x)$ going right and subtracting it going left.
Some labeling gives $\delta$ by definition. Shift it to zero at the
pin. The tree then recovers that labeling, so even off the tree
the differences agree. Thus $\dim V$ is the
number of vertices minus one. The anchor entry fixes the other pin.

Write $P_S(z)=\prod_{t\in S}(z-t)$. Both encodings first design tests
for a quotient $Z$ of smaller degree.
\begin{lemma}[Raising the degree cap]\label{padding}
Suppose lists on a set of $t$ retained rows describe polynomials
of degree at most $D_*\le k$. If $t\le q-k+D_*$, we can raise the cap
to $k$ while preserving the bijection and all labels.
\end{lemma}
\begin{proof}
Force zero at $k-D_*$ other rows $\mathcal A$. Multiply the retained
lists at $x$ by $P_{\mathcal A}(x)\ne0$ and leave remaining rows free.
The factor theorem gives inverse maps $Z\mapsto P_{\mathcal A}Z$ and
$f\mapsto f/P_{\mathcal A}$ for every choice of lists.
\end{proof}

\paragraph{Cubic fibers of the two permutations.}
For $\rho=A,D$ take $a=1,c$ respectively. The map $\tau_a(X)=a^2/(a-X)$
has the same orbits as $\rho$ since $\tau_1=A$ and $\tau_c^2=D$.
In any characteristic $\tau_a^2(X)=a-a^2/X$, so
\[
 \phi_\rho(X)=X+\tau_a(X)+\tau_a^2(X)=\frac{F_\rho(X)}{G_\rho(X)}
       =\frac{X^3-3a^2X+a^3}{X(X-a)} .
\]
Each used orbit fills a fiber by degree three. Its representative
$x_i$ gives a distinct $s_i=\phi_\rho(x_i)$ on this side. Take $x_0=e$.

\begin{lemma}[Cubic fibers]\label{fibers}
Over any finite extension $E$ of $K$, including $K$ itself, at least
$2(|E|-1)/3$ parameters $t\in E$ give an irreducible cubic
$Q_{\rho,t}=F_\rho-tG_\rho$.
\end{lemma}
\begin{proof}
A reducible cubic has a root giving $t=\phi_\rho(x)$, since
$F_\rho(0)=a^3$ and $F_\rho(a)=-a^3$. Among the $|E|-2$ points outside
the poles $0,a,\infty$ at most two are fixed and the rest occur in
triples, giving at most $(|E|+2)/3$ values.
\end{proof}

\subsection{Recovering one coloring from a passing sum}\label{recover}
For $p\ge5$ we use Lemma~\ref{scalar} (\S\ref{proof:power}) twice.
To decode a sum, vary the row to prove the normalized discriminant is a square in $K[X]$.
To build a basis of $V$, fix the rows and vary the cubic parameter in a cube test.
The binary logarithm in Lemma~\ref{ternary} comes from routing (Lemma~\ref{route}).

\begin{lemma}[Power test]\label{scalar}
Let $r\ge2$ divide $Q-1$ and let $d=rc\le\sqrt Q/100$ for a positive
integer $c$. If $H\in\F_Q[X]$ has degree at most $d$, then
\[
  \#\{x\in\F_Q:H(x)\in(\F_Q^\times)^r\}< Q/2+2d\sqrt Q
\]
unless $H$ is an $r$th power in $\F_Q[X]$.
\end{lemma}

\begin{lemma}[Comparisons from a fixed product]\label{ternary}
For $p\ge5$, $CN\log_2 q\le\min\{k,\sqrt q\}$ and $k\le q/3$,
the conclusion of Lemma~\ref{graph} holds for a sufficiently large
absolute $C$.
\end{lemma}

\paragraph{The lists.}
Choose $\sigma=\pm1$ with $q\equiv\sigma\bmod3$. Take $E=K$ for
$\sigma=1$ (split), $E=\F_{q^2}$ for $\sigma=-1$ (nonsplit).
Write $\bar g=g^q$, also acting on coefficients.
The cyclic group $\Gamma=\{g\in E^\times:\bar g=g^\sigma\}$ has order
$m_0=q-\sigma$. Choose $\lambda:E^\times\to(\F_3,+)$ with kernel
the cubes. It maps $\Gamma$ onto $\F_3$, since the index $1$ or $q-1$
is prime to three. For $g\in\Gamma$, $\J(g)=g+g^{-1}$ lies in $K$ and determines
$\{g,g^{-1}\}$ as the roots of $Y^2-\J(g)Y+1$. Their labels are
opposite, so the two lists
\[
 \eqset=\{\J(g):g\in\Gamma,\ \lambda(g)=0\},\qquad
 \neset=\{\J(g):g\in\Gamma,\ \lambda(g)\ne0\}
\]
are disjoint. Put $\good=\eqset\cup\neset$.

\paragraph{One factor for two edges.}
On $0\xrightarrow{3}1\xleftarrow{27}b$ over $\F_{31}$ take $\lambda(3)=1$.
The cubic $H=(X^3-3X+1)/19$ has no root in $\F_{31}$, with
$H(3)=1$ and $H(27)=12=3\cdot16^3$. Fix $P_+(3)=3$ and $P_+P_-=H^2$.
Irreducibility leaves three choices. Put $Z=P_++P_-$ and $g=P_+(27)/H(27)$.
\[
\begin{array}{c|c|c|c|c}
 b&1-b=\lambda(g)&P_+&P_-&Z(27)/H(27)=g+g^{-1}\\ \hline
 0&1&3H&H/3&3+21=24\\
 2&-1&3H^2&1/3&5+25=30\\
 1&0&3&H^2/3&8+4=12
\end{array}
\]
Inequality accepts the first two lines. In the first, choosing $21$ instead of $3$ at $27$
would suggest $b=2$, which needs normalized sum $30$. In each factorization the order
at $3$ fixes the order at $27$.

\paragraph{Why the degree matters.}
Test $Z(3)=24$, $(Z/H)(27)\in\neset$ and $Z/H\in\good$ everywhere.
Switching from the first sum to the second only at row $1$ gives $Z_{\rm mix}=24H-1+(X-1)^{30}$.
It passes but separates $1$ and $-2$, whereas $H(1)=H(-2)=13$ and every genuine sum depends only on $H$.
Even degree six, the largest in the table, does not suffice.
Take $Z_*=15+8X-11X^2-6X^3+3X^4-4X^5-3X^6$.
Substitution gives $Z_*(3)=24$, $(Z_*/H)(27)=25=12+13\in\neset$
and $(Z_*/H)(\F_{31})=\good\setminus\{1,2\}$, where
$\good=\{\pm1,\pm2,\pm3,\pm6,\pm7,\pm12,\pm13,\pm15\}$.
Again $H(3)=H(12)$ but $Z_*(12)=6$. The discriminant has degree $12$,
far above the limit $\sqrt{31}/100$ in Lemma~\ref{scalar}. For exact agreement below $q/3$ see \S\ref{sec:limits}.

\paragraph{Fixing the scale.}
For a general graph seek $Z=P_++P_-$ with $P_+P_-=W^2$.
Take $W\in K[X]$ without zeros in $K$, with $W(e)=1$.
Choose one $\gamma\in\Gamma$ of label $r_0-l_0\ne0$ and require
\begin{equation}\label{localpair}
          Z(x)/W(x)\in\good\quad\text{on all retained rows},
          \qquad Z(e)=\J(\gamma).
\end{equation}
Since $-1$ is a cube, the label alone would allow $3$ and $-3$
in our example, giving sums $24$ and $7$ at the anchor. Fixing the sum leaves
$\{\gamma,\gamma^{-1}\}$. Only $\gamma$ has the prescribed label.

\paragraph{Recovering the ordered pair.}
Divide the discriminant by its value at the anchor $e$.
\begin{equation}\label{eq:discr}
 \nu=\gamma-\gamma^{-1},\qquad
 \Delta=(Z^2-4W^2)/\nu^2\in K[X],\qquad \Delta(e)=1 .
\end{equation}
Since $\lambda(\gamma)\ne0$, $\nu\ne0$. At a passing row with
$Z(x)/W(x)=\J(g)$ we have $(g-g^{-1})^q=\sigma(g-g^{-1})$ and
$\nu^q=\sigma\nu$. The signs cancel, so $W(x)(g-g^{-1})/\nu$ is a square
root of $\Delta(x)$ in $K$. The undivided discriminant can be a nonsquare. Over $\F_5$,
with the zero pin on the right, take a cube root of unity $\gamma$
of label $-1$. Then $Z(e)=-1$ and $Z(e)^2-4=2$ is a nonsquare.

Let $D_*\ge1$ be an integer with $\deg Z,\deg W\le D_*$ and $2D_*\le\sqrt q/100$.
Since $\Delta(e)=1$ and $\deg\Delta\le2D_*$, at most $2D_*$ rows give zero.
If at least $2q/3$ rows pass, at least $2q/3-2D_*>0.52q$ give nonzero squares,
counting repeated values. Lemma~\ref{scalar} with $r=2$, $d=2D_*$ forces $\Delta$ to be a square in $K[X]$.
From here on we need just this square and the tests
on $T$. This distinction allows fewer rows in
\hyperref[pointwise]{Appendix~\ref*{sec:range}} and
\hyperlink{proof.high}{Theorem~\ref*{high}}.

Of the two square roots of $\Delta$, choose $U$ with $U(e)=1$. This orders the pair.
\[
 P_\pm=(Z\pm\nu U)/2,\qquad P_+P_-=W^2,\qquad P_\pm(e)=\gamma^{\pm1}.
\]
Any polynomial square root $U'$ satisfies $(U'-U)(U'+U)=0$ in $K[X]$.
Hence $U'=U$ or $U'=-U$ globally. The latter would give $P_+(e)=\gamma^{-1}$.
In the nonsplit case $\bar P_+=P_-$. At a zero of $\Delta$ the two values coincide.

For $Z=24H$ on our path,
$\Delta=H^2$ and $U=H$ give $P_+=3H$ everywhere.
For $Z_*$ instead, $Z_*+2H$ has a simple zero at $11$ with derivative
$6$, and $H(11)=8$. Thus $\Delta$ has a simple zero too.

\paragraph{Encoding a ternary digit in a factor.}
Suppose first $E=K$ and $H$ occurs once in $W$. Two copies of $H$
must be shared between $P_+$ and $P_-$. Its exponent in $P_+$
is $0,1$ or $2$, so its exponent in $g=P_+/W$ is $-1,0$ or $1$.
In the nonsplit case every copy moved to one side moves a copy of
$\bar H$ to the other, since $\bar P_+=P_-$.

Take distinct irreducibles $H$ over $E$, normalized by $H(e)=1$.
Set $H^*=1$ in the split case and $H^*=\bar H$ otherwise, choosing
one representative per two-element conjugate pair. Put
\[
  W=\prod_H HH^*,\qquad R_H=H/H^*,\qquad
  a_H=\operatorname{ord}_H(P_+)-1\in\{-1,0,1\}.
\]
Unique factorization and the values at $e$ give
\[
        P_\pm=\gamma^{\pm1}W\prod_H R_H^{\pm a_H}.
\]
Conversely every choice of digits gives polynomials with this product
and order. Their sum lies in $K[X]$ and passes \eqref{localpair},
since $R_H(x)\in\Gamma$. The multiplicities fix the factors,
the exact values at $e$ fix the scalars and the nonzero label
distinguishes the two roots.

\paragraph{A basis starting with the constant column.}
On our path $\lambda(H)=(0,1)$, so the second difference is
$1+a_H$ and $b=-a_H$. For the full graph, taking labels gives
\[
  \lambda(P_+/W)=\underbrace{\lambda(\gamma)\mathbf1}_{\text{fixed by the pins}}
             +\sum_H a_H\lambda(R_H).
\]
The columns $\lambda(R_H)$ must form a basis of $\{\delta\in V:\delta(e)=0\}$ so each coloring has unique digits.
Start with all irreducible $Q_t=Q_{\rho,t}$ from Lemma~\ref{fibers} over $E$.
Each column $\lambda(Q_t(x))$ on $T$ is constant on its side's orbits since
\[
 Q_t(\tau_a x)/Q_t(x)=G_\rho(\tau_a x)/G_\rho(x)=(a/(x-a))^3.
\]
Vary $t$ with the rows fixed. If these columns fail to span all
labels on one side, a nonzero functional on its orbits kills every
column. Lift its coefficients to $a_i\in\{0,1,2\}$. For every irreducible $Q_t$,
\[
 \prod_i(F_\rho(x_i)-tG_\rho(x_i))^{a_i}\in(E^\times)^3.
\]
The $s_i$ are distinct, so this polynomial in $t$ has a root of
multiplicity one or two. Its degree is at most $2m$, hence at most
$\sqrt{|E|}/100$ even rounded up to a multiple of three for large $C$.
Lemma~\ref{scalar} allows fewer than $0.52|E|$ successes, contradicting Lemma~\ref{fibers}.

Together the columns span $V$. Complete $\mathbf1$ to a basis with
$\dim V-1$ of them. Normalize each by subtracting its value at $e$
times $\mathbf1$, i.e.\ take $H=Q_t/Q_t(e)$. Passing from $H$ to $R_H$
preserves the column in the split case and negates it otherwise, since
$\lambda(H/\bar H)=(1-q)\lambda(H)$ on $T$.

Independence gives squarefree $W$. Repeated factors would give
identical columns even across sides. In the nonsplit case conjugate
factors give opposite columns and a self-conjugate factor gives zero.

\begin{proof}[Proof of Lemma~\ref{ternary} (assembling the table)]
Copy a coloring to the trees and expand $\delta$ in the basis.
All basis columns except $\mathbf1$ vanish at $e$, so its coefficient is $r_0-l_0=\lambda(\gamma)$.
The other coefficients give the digits in $\delta=\lambda(P_+/W)$.
Each of the $d=\dim V-1\le m-1$ digits uses one cubic or a conjugate
pair and contributes at most six to each degree. Thus $D_*=\max(1,6d)$ bounds the degrees of $W,P_\pm,Z$.
Large $C$ gives $D_*\le k$, $2D_*\le\sqrt q/100$ and $m\le q-k$.
Impose \eqref{localpair} on $q-k+D_*\ge2q/3$ rows including $T$.
Require equality on copy edges and the permitted outcomes elsewhere on $T$.
By Lemma~\ref{padding} the lists are $\eqset,\neset$ scaled by
$P_{\mathcal A}(x)W(x)$, fixed before choosing the tests.

Conversely, divide a fitting $f$ by $P_{\mathcal A}$ and recover the ordered pair.
Read $\delta=\lambda(P_+/W)$ on $T$. The reciprocal roots have opposite labels,
so both give the same answer to the equality test. Every comparison passes.
Factorization expresses $\delta$ in the basis of $V$ with the prescribed anchor entry,
so the signed sum around each cycle is zero. Propagating from the zero pin
recovers the unique coloring, with the other pin fixed by $\delta(e)$. Contracting
and recopying the equality trees preserves $\delta$. Its unique coordinates modulo three
restore the digits in $\{-1,0,1\}$. With $\gamma$ they restore both summands and $f=P_{\mathcal A}(P_++P_-)$.

Enumerate $E$ for cubic root tests and labels (by powering), and use
Gaussian elimination for the basis. To decode, compute $P_+$ directly.
Start at $P_+(e)=\gamma$. In $P_+^2-ZP_++W^2=0$ the multiplier of
each new coefficient of $P_+(e+t)$ is $2\gamma-Z(e)=\nu\ne0$.
Solving through order $D_*$ recovers the polynomial in deterministic
time $\poly(q)$, without factoring it.
\end{proof}

\subsection{Why the power test works}\label{proof:power}
\begin{proof}[Proof of Lemma~\ref{scalar}]
We use Stepanov's method~\cite{stepanov}, cf.\ \cite[\S2.2]{koppartyNotes}
for squares. Write $n=(Q-1)/r$. Assume at least $Q/2+2d\sqrt Q$
successes $H(x)^n=1$. Seek $A,B\in\F_Q[X,T]$ making
$\Psi=A(X,X^Q)+B(X,X^Q)H(X)^n$ vanish to order $m<Q$ at every success.
At a success $x$, substituting $x+z$ in $\Psi$ leaves the second argument
$(x+z)^Q=x+z^Q\equiv x\bmod z^m$. As $H(x)^n=1$, it suffices to impose over $\F_Q(X)$
\begin{equation}\label{jet}
 A(X+z,X)+B(X+z,X)\big(H(X+z)/H(X)\big)^n\equiv0\pmod{z^m}.
\end{equation}
Choose even $m$ with $\sqrt Q/2\le rm\le2\sqrt Q/3$, possible since
$r\le d\le\sqrt Q/100$. Then $50c\le m<Q/2$. Take
\[
 b=rm^2,\quad \deg_X A,\deg_X B<b,\quad
 \deg_T A<m/2+c,\quad \deg_T B<m/2 .
\]
At order $i$ multiply \eqref{jet} by $H(X)^i$. Each occurrence of
$(H(X+z)-H(X))/H(X)$ costs at least one power of $z$, so all denominators
clear, adding at most $id$ to the degree. Thus the number of linear
conditions is at most
\[
 m(b+m/2+c)+d\binom m2<mb+dm^2=(m+c)b
\]
since $m/2+c\le m$ and $d\ge2$. This leaves a nonzero pair.
As $rb+d=(rm)^2+d<Q$ and $\deg H^n\le c(Q-1)$, we have
$\deg\Psi<(m/2+c)Q$. The successes force $\Psi=0$ since
$cQ/m\le2d\sqrt Q$.

To isolate one factor $H(X)$, raise $-A(X,X^Q)=B(X,X^Q)H(X)^n$ to the
$r$th power and multiply by $H(X)$. Now $rn+1=Q$ and the coefficients
of $H$ lie in $\F_Q$, so $H(X)^{rn+1}=H(X^Q)$. Thus
\[
 (-A(X,T))^rH(X)=B(X,T)^rH(T)\qquad\text{at } T=X^Q.
\]
Both sides have $X$-degree below $rb+d<Q$. Under this substitution
$X^iT^j$ becomes $X^{i+Qj}$. Division of the exponent by $Q$ recovers $i$
as the remainder and $j$ as the quotient. Thus the identity holds in $\F_Q[X,T]$.

Keep $X$ free and specialize only $T$. A nonzero coefficient of $A$ or $B$
as a polynomial in $X$ has $T$-degree below $m<Q/2$. More than $Q/2$ points
pass the test, so choose a success $t$ where this coefficient stays nonzero.
As $H(t)=v^r\ne0$ for some $v\in\F_Q$,
both sides are nonzero and $H=(vB(X,t)/(-A(X,t)))^r$.
In lowest terms the denominator is constant since the $r$th power is polynomial.
\end{proof}

\subsection{Linear tests on the same orbit graph}\label{sec:trace}
The linear construction for characteristics two and three works more
generally over $K=\F_q$ with $q=p^h$ and $h\ge2$. The absolute trace is onto since its polynomial
is nonzero of degree below $q$. Thus $y\mapsto y^p-y$, with kernel $\F_p$, has image
$\ker\Tr$ by dimension. For $1\le u<h$ choose an $\F_p$-linear
surjection $\ell:K\to\F_p^u$ vanishing on $\F_p$. Write
$\ell(y)=\eta(y^p-y)$ by extending the induced map on $\ker\Tr$
linearly to $K$. A row given $y^p-y$ can read $\ell(y)$.

We need one rational solution $G/C$ vanishing at infinity
(proof in \S\ref{app:estimate}, second use in \S\ref{kernel}).
\begin{lemma}[Complete trace test]\label{complete}
Let $K=\F_q$, $q=p^h$, $p$ prime and $h\ge2$. Write $\Tr$ for the absolute trace.
Put $t=\lceil h/2\rceil$, $P=p^t$, $B=q/P$ and
$d_h=P/p=p^{\lfloor(h-1)/2\rfloor}\le B$.
Suppose $C,N\in K[X]$, $1\le c=\deg C\le d_h$ and $\deg N<pc$.
Then
\[
  \Tr(N(x)/C(x)^p)=0\quad(x\in K,\ C(x)\ne0)
  \iff
  N=G^p-C^{p-1}G,\quad G\in K[X],\quad \deg G<c .
\]
This $G$ is unique. Roots of $C$ may be repeated or lie outside $K$.
For every $p,h$ the bound on $c$ is sharp uniformly over $C$.
Whenever the conditions hold and $N\ne0$, the second term dominates, so
$\deg N=(p-1)c+\deg G$.
\end{lemma}

\paragraph{Encoding the full space.}
Use $V$ over $\F_p$, imposing the pins later.
Here $c$ denotes a degree, independent
of the scale in $D$. With $m=|T|\ge1$, put
\[
 n=u\dim V,\qquad b=3n,\qquad c=b+m,\qquad D_*=(p-1)c-1.
\]

\begin{lemma}[Linear encoding]\label{additive}
Suppose $c\le d_h$, $D_*\le k$ and $h(D_*+1)+m\le q-k$.
There are lists for which the fitting polynomials of degree at most $k$
are in bijection with $V^u$, with each entry readable on its own row of $T$.
Restrictions on each entry may be imposed after the rows are chosen.
Construction and both maps take deterministic time $\poly(q)$.
\end{lemma}
\begin{proof}
\emph{Choose a basis.}
On each side take $\phi=F_\rho/G_\rho$ from Lemma~\ref{fibers}. Use
columns $\ell(R(x))$ on $T$ for
\[
 R=\frac{\alpha}{\phi-t}=\frac{\alpha G_\rho}{Q_t},\qquad
 \alpha\in K^\times,\qquad Q_t=F_\rho-tG_\rho\ \text{irreducible over }K.
\]
Take as many distinct $t$ as used orbits. The matrix $(1/(s_i-t))_{i,t}$
is invertible. A vanishing combination of the fractions has numerator
of degree below the number of zeros $s_i$, and evaluating this zero
numerator at each pole gives zero coefficients. Varying $\alpha$ and
applying $\ell$ therefore spans all vector labels on this side.

Together the two pools span $V^u$. Choose a basis greedily, removing
each chosen denominator from both pools. Each starts with at least
$2(q-1)/3\ge\sqrt q\ge c=m+3n$ choices, so after fewer than $n$
steps at least $m$ remain per side and the spanning argument still
applies. For $m=O(\sqrt q)$ and large $q$ we could even discard
$(h-1)m$ per side beforehand, since $n\le(h-1)m$ and $hm=o(q)$.

\emph{Store the coefficients.}
Call the chosen fractions $R_j$ with distinct denominators $Q_j$
and set $M=\prod_j Q_j$, monic of degree $b$. We need $C=M$ on $T$
to read the labels and $C\equiv MR_j\bmod Q_j$ to isolate digit $j$.
Interpolate a monic $S$ of degree $m$ with values $1-\sum_jR_j$
on $T$. Then $C=M(S+\sum_jR_j)$ is monic of degree $c$ with these
values and residues. Each residue is nonzero as $Q_j$ divides
neither $M/Q_j$ nor the numerator of $R_j$.

For basis coordinates $a_j\in\F_p$ put
\begin{equation}\label{addstore}
          G_0=M\sum_j a_j R_j,\qquad
          Z=\frac{G_0^p-C^{p-1}G_0}{M}.
\end{equation}
Since $\deg G_0<b$ and $G_0\equiv a_jC\bmod Q_j$, the numerator
is divisible by $M$ and $\deg Z\le D_*$. At each $x$ with $C(x)\ne0$
require
\begin{equation}\label{tracetest}
                \Tr\big(M(x)Z(x)/C(x)^p\big)=0 .
\end{equation}
The argument is $(G_0/C)^p-G_0/C$, so our encoding passes. On $T$,
where $C=M$, the reading is
\[
 \eta(Z(x)/M(x)^{p-1})=\ell(G_0(x)/M(x))=\sum_j a_j\ell(R_j(x)).
\]

\emph{Recover the coefficients.}
Conversely any passing $Z$ of degree at most $D_*$ has
$\deg(MZ)\le pc-m-1$. Lemma~\ref{complete} gives
$MZ=G^p-C^{p-1}G$ with $\deg G<b$ by the degree formula.
Modulo each $Q_j$ the ratio $G/C$ is fixed by the $p$th power map,
hence equals a digit $a_j\in\F_p$. Thus $G-G_0$ is divisible by $M$
and has degree below $b$, giving $G=G_0$ and exactly \eqref{addstore}.

On polynomials of degree at most $D_*$ the trace tests alone have rank $h(D_*+1)-n$ over $\F_p$. Those on $T$ are independent by interpolation
($D_*\ge m-1$), since $C=M\ne0$ there and the trace is onto.
Extend them to a basis, retaining at most $q-k$ rows. List all symbols
passing \eqref{tracetest} on these rows and restrict readings on $T$ as desired.
Lemma~\ref{padding} rescales lists and forces zeros. Enumeration, interpolation
and linear algebra take time $\poly(q)$ in both directions.
\end{proof}

With the same lists, raising the cap by one multiplies the solution count
by $q$ (\S\ref{sec:jump}, p.~\pageref{sec:jump}).

\begin{lemma}[Three colors by linear tests]\label{lin:graph}
For $q=p^h$, $h\ge2$ and sufficiently large absolute $C$, the conclusion
of Lemma~\ref{graph} holds whenever
\[
      CN\log q\le \min\{k/p,d_h,(q-k)/(hp)\}.
\]
\end{lemma}
\begin{proof}
The bound on $d_h$ forces $h\ge3$. Take $u=2$ for $p=2$, $u=1$
otherwise. Represent colors by distinct $0,\alpha,\beta\in\F_p^u$.
Set the first pin to zero and require $\alpha$ at the second.
For $p\ne3$ add an edge from the first pin to each other vertex to
restrict its color to these three choices. On each such edge and on the
anchor, negate the prescribed differences if that edge's copy of the
first pin is on the right.

Since $d_h\le\sqrt q$, Lemma~\ref{route} places this enlarged graph
with $m=O(N\log q)$, so $c=3u\dim V+m\le7m$. Thus $D_*<pc$, and
the three bounds for large $C$ imply $D_*\le k$, $c\le d_h$,
$h(D_*+1)+m\le q-k$. Apply Lemma~\ref{additive}, requiring zero on
copies and the permitted differences on comparisons, with zero
denoting equality. All colors are recovered from the first pin.
\end{proof}

\subsection{Proof of the complete trace test}\label{app:estimate}
\begin{proof}[Proof of Lemma~\ref{complete}]
Write $L(G)=G^p-C^{p-1}G$. Dividing by $C^p$ gives
$(G/C)^p-G/C$ of trace zero wherever defined. For $0\ne G$ of
degree below $c$ the second term leads, giving the degree formula
and uniqueness by additivity.

For a passing $N$ cancel degrees $pc-1$ down to $(p-1)c$.
At degree $(p-1)c+j$ subtract $L(aX^j)$ with $-a\operatorname{lc}(C)^{p-1}$
equal to the current coefficient.
The monomials sum to $G$. Suppose the passing remainder $R=N-L(G)$
is nonzero. Put $d=(p-1)c-\deg R$, so $1\le d\le P-c$ since $pc\le P$.

Split the trace of $H=R/C^p$ after $t$ terms. We will rule out cancellation
by comparing exponents modulo $P$. Clear denominators with one spare factor of $C$,
\[
 U=C^{P+1}\sum_{j=0}^{t-1}H^{p^j},\qquad
 V=C^{B+1}\sum_{j=0}^{h-t-1}H^{p^j}.
\]
The largest denominators are $C^P,C^B$, so $U,V$ vanish at zeros
of $C$. Elsewhere on $K$,
$U+V^P=C^{P+1}\Tr(H)=0$ since $C^{q+P}=C^{P+1}$ there.

For $A=P$ or $B$ the terms have degrees $(A+1)c-(c+d)p^j$, so
$\deg U=cP-d<q$ and $\deg V=cB-d$. The leading exponent of $U$
has remainder $P-d\ge c$ modulo $P$. Every exponent of $V$ is
$i+jB$ with $0\le i<B$, $0\le j<c$. On $K$,
$(x^{i+jB})^P=x^{iP+j}$ since $x^q=x$. Since $c\le B\le P$, this represents
$V^P$ in degree below $q$ with every remainder below $c$. The leading
term of $U$ survives, contradicting uniqueness of interpolation.
\end{proof}

\paragraph{Sharpness.}
Choose $a\in K$ with $a^P\ne a$. On $K^\times$,
\[
 H=\frac{a^P}{X^{P+1}}-\frac{a}{X^{B+1}}
   = (a/X^{B+1})^P-a/X^{B+1}
\]
as functions by $x^q=x$, so the trace vanishes. The rational function on the
left has pole order $P+1$ at zero even if $P=B$. Every pole order
of $Y^p-Y$ is divisible by $p$. For any nonzero polynomial $D$ take
$C=DX^{P/p+1}$ and $N=C^pH$. This clears the pole and gives
$\deg N<p\deg C$ since $H$ vanishes at infinity. A representation
would give $Y=G/C$, impossible. These repeated-root examples cover
every $c>d_h$.

\paragraph{The same path at Johnson's cutoff.}
For the two-edge path of Section~\ref{comparison} take $K=\F_{3^9}$ with
scale $c$ in $D$ of degree nine. The addresses $x=c+1$ and
$y=-c^2=D^2(x)$ share a right orbit. They avoid fixed points and
infinity orbits ($0,\infty,\pm1,\pm c$), and $y$ differs from
$x,-1/c,c/(c+1)$ by the degree of $c$. Pin the left end of $x$
to $0$ and the common end to $1$. Inequality at $y$ gives terminal
colors $0,2$ and left-to-right differences $(1,1),(1,-1)$.

Now $u=1$, $m=n=2$, $\deg C=8\le d_h=81$, $D_*=15$.
Extend the two reading-row trace checks, independent by interpolation,
to a basis of $9\cdot16-2=142$ checks and force three zeros elsewhere.
Since $14<\log_2(3^9)<15$ and
$4\cdot18^2\cdot15<3^9<4\cdot19^2\cdot14$, the cutoff is $\D(3^9)=18$.
There are two polynomials. Keeping only readings and forced zeros would
allow adding $(X-x)(X-y)$ to $Z$. Keeping all lists unchanged and raising
$k$ to $19$ gives $2\cdot3^9=39\,366$ polynomials (\S\ref{sec:jump}).

\subsection{Completing the proof of Theorem~\ref*{single}}\label{completion}
\begin{proof}[Proof of Lemma~\ref{graph}]
For $p\ge5$ use Lemma~\ref{ternary}. For $p=2,3$ use
Lemma~\ref{lin:graph}, since $d_h\ge\sqrt q/p$ and
$(q-k)/(hp)\ge2q/(3p\log q)\ge\sqrt q/p$ for large $q$.
\end{proof}

\begin{proof}[Proof of Theorem~\ref{single}]
Compose Lemmas~\ref{logic} and~\ref{graph} with $N=O(s)$. The
bijections take time $\poly(q)$ in both directions. The input
comparisons read the bits on separate rows.
\end{proof}

At Johnson's bound this gives NP- and $\#\mathrm P$-completeness
by Corollary~\ref{cor:decision}. Weighting those same rows in
\eqref{eq:identity} gives VNP-completeness by Corollary~\ref{cor:vnp}.

\clearpage
\paperpart{The cost of programmability}\label{part:cost}
Changing $S_2$ from $\{0,1\}$ to $\{2\}$ on page~1 turns equality into XOR.
We can similarly fix the program inputs of a universal circuit in Theorem~\ref{single}.
Even programs the compiler never emits must give one polynomial per accepting input.

\section{One table for many circuits}\label{programs}
Use $s$ data rows and $b$ switch rows, all distinct, each with
fixed disjoint lists labeled $0,1$. Program $u\in\bit^b$ opens
only list $u_j$ at switch $j$, changing nothing else.
Both lists stay open at data rows and read out $x\in\bit^s$.

A table is \emph{universal for size $s$} if some
$U_s:\bit^b\times\bit^s\to\bit$ satisfies two conditions.
For \emph{every} $u$, readout maps fitting polynomials of degree at most $k$
bijectively onto inputs accepted by $U_s(u,\cdot)$, which has circuit
size $O(s)$ with an absolute constant. Every $n$-input circuit $\mathcal C$ of size at most $s$ must have
a program $u_{\mathcal C}$ realizing it with unique zero padding,
\begin{equation}\label{eq:program}
 U_s(u_{\mathcal C},x)=\mathcal C(x_1,\ldots,x_n)
                     \land\bigwedge_{n<i\le s}\neg x_i .
\end{equation}

\begin{theorem}[Optimal field sizes]\label{opt}
Let $k=\D(q)$ and allow the field to be chosen. For a separate table
require the same bijection and readout on the actual inputs, with one symbol
per data label. For universal tables we impose no bound on data list sizes.
The least field sizes are as follows.
\begin{center}\normalfont
\begin{tabular}{@{}ll@{}}
\toprule
Requirement & Field size\\
\midrule
A separate table for each circuit of size at most $s$, worst case
  & $\Theta(s^2\log s)$\\
One universal table & $\Theta(s^2\log s)$\\
One universal table with one symbol per switch label & $\Theta(s^2\log^3 s)$\\
\bottomrule
\end{tabular}
\end{center}
\noindent
The first row maximizes over circuits after minimizing over fields
and tables. Each construction uses one symbol per data label and a field
depending only on $s$. Both universal constructions attain the optimal switch count
$\Theta(s\log s)$. The orders persist if any singleton requirement is relaxed
to at most $H$ symbols per label for fixed $H\ge1$.
\end{theorem}

The first and last orders hold even on squares of odd primes
(Appendix~\ref{odd-layout}). For the middle one use a trace bit.
Over $\F_{16}$, with trace first, $\mathsf{1***}$ allows
eight symbols, leaving three bits for data.
\begin{theorem}[Fixed circuits and trace switches]\label{sharp}
Let $s\ge2$, $q=4^m$ and $\min\{k,\sqrt q\}\ge Cs$ for a sufficiently
large absolute $C$. The following bounds suffice with one symbol per data label.
\begin{itemize}
\setlength{\itemsep}{1pt}\setlength{\parskip}{0pt}\setlength{\topsep}{1pt}
\item $q-k\ge Cs$ for a separate table for each circuit of size at most $s$.
\item $q-k\ge Cs\log s$ for one universal table with $O(s\log s)$ switches,
each partitioning $K$ into two affine hyperplanes over $\F_2$.
\end{itemize}
Construction, programming and both directions of the bijection take
deterministic time $\poly(q)$. Conversely, over any finite field,
if the two lists at each switch cover $K$, every universal table requires
$q-k\ge(1-o(1))s\log s$, even with arbitrary data lists.
\end{theorem}

Over prescribed fields Theorem~\ref{single} lets us turn program
inputs into switches, allowing larger lists per label.
\Needspace{6\baselineskip}
\begin{theorem}[One table over a prescribed field]\label{main}
For a sufficiently large absolute $C$, over any given $K$, if $s\ge2$ and
\[
            Cs\log s\log q\le\min\{k,\sqrt q\},\qquad k\le q/3 ,
\]
there is a universal table for size $s$ with $O(s\log s)$ switches.
Construction, programming and both maps take deterministic time
polynomial in $q$.
\end{theorem}

For $\D(q)\le k\le q/3$, $q\ge C's^2\log^5s$ suffices by the
calculation for Theorem~\ref{single} with size $O(s\log s)$.

\paragraph{Fitting a program at degree $O(s)$.}
An invertible binary matrix $\Phi$ maps $u$ to controls and inversions.
For every $u,x$ we find the records before solving for the polynomial.
\[
 u\ \xrightarrow{\text{Lemma~\ref{controls}}}\ \underbrace{\Phi u}_{\text{controls and inversions}},
 \quad
 (x,\Phi u)\ \xrightarrow{\text{\S\ref{placement}}}\ \underbrace{a}_{\text{records and data}},
 \quad
 (a,u)\ \xrightarrow{\text{Lemma~\ref{controls}}}\ \underbrace{U}_{\text{one polynomial}} .
\]
The middle step packs $O(s\log s)$ signals into $O(s)$ records. Fixing any program leaves
$O(s)$ gates. To compile, use $\Phi^{-1}$ to set controls with zero inversions.
After \S\ref{gate} one can skip the proof of Lemma~\ref{transfer} and resume
at \S\ref{affine}. Section~\ref{sec:cost} proves optimality.
\section{Programming with trace bits}\label{sec:binary}
Put $P=2^m$, $F=\F_P$ and $K=\F_{P^2}$. Each symbol in $K$ has two coordinates over $F$.
The first stores a site's record. For $u=0$ the second reads a linear combination of neighboring
records. A program can flip bits of the second reading without changing the first.

\subsection{Two readings of one symbol}
Let $X$ be a set of $n$ sites on $\PP^1(F)$, and let
$\rho_1,\ldots,\rho_G$ be fractional linear maps of order two over $F$.
Given arbitrary weights $\lambda_{xj}\in F$, define
\begin{equation}\label{eq:neighbor}
           (Ma)_x=\sum_{j=1}^G\lambda_{xj}a_{\rho_j(x)}
              \quad (x\in X), \qquad a_y=0\text{ off }X.
\end{equation}
Use zero rows of $M$ at data sites $D\subseteq X$.

\begin{lemma}[Two readings]\label{transfer}
In this lemma $F=\F_P$ may have any characteristic and $K=\F_{P^2}$.
Put $\ell=(4G+2)n$ and assume $P\ge4\ell$.
There are $2\ell$ distinct addresses $T\subset K$, one per site
and the rest auxiliary. A site reads its symbol as $(a_x,c_x)\in F^2$
by an invertible $F$-linear map. Each auxiliary row imposes one
nonzero homogeneous $F$-linear condition on its symbol.
Among polynomials $Z$ of degree below $\ell$ passing these conditions,
every $a\in F^X$ occurs exactly once and $c=Ma$.
All the maps and conditions can be found in deterministic time $\poly(q)$.
\end{lemma}

For instance, $c_x=a_y+\alpha a_z$ with $\alpha\in F\setminus\F_2$
identifies both bits $a_y,a_z$. One list can therefore test $a_x=a_ya_z$.
Four extra bits specify a truth table.

Auxiliary sites allow affine neighbors $e-\xi x$ as well (\S\ref{affine}).

\subsection{An identity forced by trace checks}\label{kernel}
In characteristic two put $P_T=\prod_{t\in T}(z-t)$. For the zero program use $U=Z^2+P_T Z$.
On $T$ read $Z(t)=\sqrt{U(t)}$. Off $T$, $U/P_T^2=(Z/P_T)^2+Z/P_T$ has trace zero.

\begin{lemma}[Kernel of the trace checks]\label{kernel-lemma}
Let $|T|=2\ell\le P/2$ and $\deg U<3\ell$. For $v\notin T$ set
\begin{equation}\label{external}
 E_v(U)=\Tr_{K/\F_2}\big(U(v)/P_T(v)^2\big).
\end{equation}
All $E_v(U)$ vanish if and only if $U=Z^2+P_T Z$ for a unique
polynomial $Z$ of degree below $\ell$.
\end{lemma}
\begin{proof}
For $\ell=0$ only zero is possible. Otherwise apply
Lemma~\ref{complete} with $p=2$, $h=2m$, $C=P_T$ and $N=U$.
Here $c=2\ell\le P/2=d_h$. For $U\ne0$ the degree rule gives
$\deg Z<3\ell-2\ell=\ell$.
\end{proof}

\subsection{Independent control of the second readings}\label{sec:control}
Apply the readings and tests of Lemma~\ref{transfer} to $\sqrt{U(t)}$ on $T$.
We no longer assume that one polynomial $Z$ of degree below $\ell$ gives all these
values. Impose $c|_D=0$. Taking square roots is $\F_2$-linear, so all these tests
are binary linear. Select $b$ bits $\pi c$ in a binary basis at sites in $X\setminus D$.
Throughout, $n=|X|$ counts the original sites. Extra sites may be counted
as auxiliary rows if each imposes one nonzero homogeneous $F$-linear
condition and every $a$ still has a unique extension with $c=Ma$ on $X$.

\begin{lemma}[Independent controls]\label{controls}
We can fix some external checks $E_v$ to zero and use exactly $b$
others as switches so that for every program $u\in\bit^b$ and every first array $a\in F^X$ there is exactly
one passing polynomial $U$ of degree below $3\ell$. It satisfies
\begin{equation}\label{eq:offset}
                         \pi c=\pi Ma+\Phi u
\end{equation}
for an invertible binary matrix $\Phi$. The construction uses
$(4\ell-|D|)m$ external addresses and takes deterministic time $\poly(q)$.
\end{lemma}
\begin{proof}
Work over $\F_2$ on the space $\mathcal U$ of polynomials of degree below $3\ell$ passing on $T$.
Interpolation on $T$ makes the bits of $(a,\pi c)$ independent since $\pi$ avoids $D$.
Each of the $2\ell-n$ auxiliary rows and $|D|$ data rows removes $m$ bits independently,
so $\dim\mathcal U=(4\ell+n-|D|)m$.

When all external checks vanish, Lemmas~\ref{transfer} and~\ref{kernel-lemma} give exactly
one $U_a=Z_a^2+P_T Z_a$ for each $a$, with $c=Ma$. Hence the bits of $a$ and the external checks span
$\mathcal U^*$, since their common kernel is $\{U_0\}=\{0\}$.

Extend $(a,\pi c)$ to a basis of $\mathcal U^*$ with external checks $B_0$.
Keep $(a,B_0)$ and complete it with $b$ external checks $B_1$ in place of $\pi c$.
Fix $B_0=0$ and use $B_1$ as switches.

On the subspace $a=0$, $B_0=0$, both $B_1$ and $\pi c$ give coordinates.
Let $W_u$ be its unique element with $B_1=u$. The change of coordinates gives
$\pi c(W_u)=\Phi u$ for an invertible binary matrix $\Phi$.
For general $a$ the unique solution is $U_a+W_u$, giving \eqref{eq:offset}.
\begin{center}
\small
\begin{tabular}{@{}lccc@{}}
\toprule
Polynomial & First readings & Selected bits & Switches $B_1$\\
\midrule
$U_a$ & $a$ & $\pi Ma$ & $0$\\
$W_u$ & $0$ & $\Phi u$ & $u$\\
$U_a+W_u$ & $a$ & $\pi Ma+\Phi u$ & $u$\\
\bottomrule
\end{tabular}
\end{center}
Gaussian elimination gives $\Phi$ and the $\dim\mathcal U-nm=(4\ell-|D|)m$ checks in
$B_0,B_1$. Each switch splits $K$ into two affine hyperplanes by a nonzero trace functional.
Leave all remaining external checks free. They vanish on $U_a$, so they depend only on $u$.

For $U=U_a+W_u$, one polynomial $Z$ of degree below $\ell$ gives all the
values $\sqrt{U(t)}$ on $T$ if and only if $u=0$. For $u=0$ take $Z_a$.
Conversely, any such $Z$ forces $c=Ma$ by Lemma~\ref{transfer}, so \eqref{eq:offset} gives $\Phi u=0$ and $u=0$.
\end{proof}

\subsection{A two-input gate with six switches}\label{gate}
Use $P=2^{10}$ with basis $1,\alpha,\ldots,\alpha^9$.
Store bits $x,y$ at $D=\{1,\alpha\}$ with $c|_D=0$, and bit $z$ at $0$. Translations by $1,\alpha$
give $(Ma)_0=x+\alpha y$. By Lemma~\ref{controls} the low six bits of $c_0$ are \mbox{$(x,y,0,0,0,0)+\Phi u$}.
\begin{center}
\begin{tikzpicture}[x=1.12cm,y=1cm,font=\small]
\foreach \x/\w/\bitname/\lab in {0/1/i/{x+i},1/2/j/{y+j},2/4/{t_{00}}/{t_{00}},3/8/{t_{10}}/{t_{10}},4/16/{t_{01}}/{t_{01}},5/32/{t_{11}}/{t_{11}}}{
\node[text=teal] at (\x+.5,1.43) {$\w$};
\node at (\x+.5,.94) {$\bitname$};
\ifnum\x<2
 \fill[gold!8] (\x,0) rectangle ++(1,.68);
\else
 \fill[mist] (\x,0) rectangle ++(1,.68);
\fi
\draw[ink!60] (\x,0) rectangle ++(1,.68);
\node at (\x+.5,.34) {$\lab$};}
\node[gold] at (1,-.28) {arguments};
\node[anchor=east,text=teal] at (-.2,1.43) {weight};
\node[anchor=east,text=ink] at (-.2,.94) {$\Phi u$};
\node[teal] at (4,-.28) {truth table};
\node[anchor=east,text=ink] at (-.2,.34) {$c_0$};
\node[anchor=west,text=ink] at (6.2,.34) {$\cdots$};
\node[anchor=west] at (7,.57) {\setlength{\arraycolsep}{3.4pt}$\begin{array}{r|cccccc}
 \text{switch alone}&1&2&3&4&5&6\\\hline
 \text{column of }\Phi&33&23&48&62&21&18\\
 i&1&1&0&0&1&0\\
 t_{11}&1&0&1&1&0&0\\\hline
 \text{omitted check}&0&1&1&1&1&0
\end{array}$};
\node[anchor=north] at (5.78,-.59) {$u_1\cdots u_6\mapsto\Phi u\qquad
 \text{\textcolor{teal}{equality}}\ \ 110001\mapsto36\qquad
 \text{\textcolor{teal}{XOR}}\ \ 100111\mapsto24\qquad
 \text{\textcolor{teal}{AND}}\ \ 011011\mapsto32$};
\end{tikzpicture}
\end{center}
Read $\Phi u=(i,j,t_{00},t_{10},t_{01},t_{11})$ in order of increasing weight.
The test $z=t_{x+i,\,y+j}$ defines the output for all 64 programs.
To realize $z=f(x,y)$ set $t_{rs}=f(r+i,s+j)$. Since $\Phi$ is invertible,
each choice of shift and truth table determines one program.

XOR the active columns of $\Phi$. At $u=0$ we have $W_0=0$ and $z=0$. Switch 5 alone gives $21=1+4+16$.
Weight $1$ flips $x$ and weights $4,16$ set $t_{00}=t_{01}=1$.
Thus $z=1$ exactly when $x+1=0$, giving $z=x$.
For XOR, $33\oplus62\oplus21\oplus18=24=8+16$ sets $t_{10},t_{01}$.
With $z=1$, equality and XOR reproduce page~1 and AND accepts only $(1,1)$.

The last row agrees with $i+t_{11}$ on each column, hence on every program by linearity.
For $z=x$ we need $t_{11}=1+i$, so imposing zero here would rule out every program for this gate.
Page~\pageref{six-parameters} gives the parameters and counts the surviving programs.
\section{Recovering neighbors by interpolation}\label{sec:transfer}
Interpolation mixes every input into every reading. How can we pick out
just one neighbor? In characteristic two, to read $a_1$ at $0$ using
the shift $z\mapsto z+1$, we will get the fractions
\[
             \frac{1}{(z-x)(z+1-y)}\qquad (x,y\in X).
\]
Only $(x,y)=(0,1)$ gives $1/z^2$. All other fractions have at most
a simple pole at zero. We show how to read the coefficient of $1/z^2$
using auxiliary points away from the sites.

\begin{proof}[Proof of Lemma~\ref{transfer}]
For $n=0$ take $Z=0$. Otherwise choose a point outside $X$ and
all $\rho_j(X)$ as infinity, conjugating the maps accordingly.
This is possible since $(G+1)n<P+1$. Write $\bar z=z^P$,
$\tau(z)=z+\bar z$ and $P_S(z)=\prod_{v\in S}(z-v)$.

\paragraph{Out to the auxiliary points and back.}
Take an $\ell$-set $A\subset F$ containing $X$. For $B$ take $2n$
points of $F\setminus A$ and, per involution $\rho$, $2n$ unused
nonrational pairs $t,\bar t$ with $\bar t=\rho(t)$.
Indeed for $\rho(z)=(az+b)/(cz+e)$ the equation $z^P=\rho(z)$
has $P+1$ distinct projective roots. A repeated finite root would
satisfy $cz^P=a$, contradicting $ae-bc\ne0$. When $c=0$ the $P$
finite roots are joined by infinity. Iteration gives $z^{P^2}=z$.
At most two roots are rational since they must be fixed by $\rho$.
Thus $P\ge4\ell$ leaves room for greedy choices. Set $T=A\cup B$.

Fix $\beta_0\in K\setminus F$. Write $Z=g+\beta_0 f$ with $f,g\in F[z]$
of degree below $\ell$. On $A\setminus X$ require $f=0$. At the
sites read $a_x=f(x)/P_A'(x)$ and $c_x=g(x)/P_B(x)$.
Interpolation on $A$ and on $B$ gives
\begin{equation}\label{interp}
 f(t)=P_A(t)\sum_{y\in X}\frac{a_y}{t-y}\quad(t\in B),\qquad
 c_x=-\sum_{t\in B}\frac{g(t)}{(t-x)P_B'(t)}.
\end{equation}
We will use $g(t)$ to bring back $f(\bar t)$, introducing
$\bar t-y=\rho(t)-y$ as the second denominator.

\paragraph{Two lines at a pair.}
For each pair choose a representative $t$, a direction $d_t\in K^\times$
and a weight $\lambda_t\in F$. Require
\[
 Z(t)\in d_t F,\qquad
 \overline{Z(\bar t)}\in d_t(\bar\beta_0+\lambda_t)F .
\]
The two symbols on the left differ by $(\beta_0-\bar\beta_0)f(t)$,
so the complementary lines determine them uniquely. Explicitly,
\begin{equation}\label{orbit-value}
 g(t)=\lambda_t f(t)+(\bar\beta_0+\lambda_t)
                         \frac{d_t}{\bar d_t} f(\bar t).
\end{equation}
Indeed, adding $\beta_0 f(t)$ gives
$d_t\tau((\beta_0+\lambda_t)f(t)/d_t)$. Adding $\bar\beta_0 f(t)$
instead gives $d_t(\bar\beta_0+\lambda_t)\tau(f(t)/d_t)$.
Set $g(\bar t)=\overline{g(t)}$. At rational $v\in B$ require
$g(v)=w_v f(v)$ with $w_v\in F$.

\paragraph{Reading the double pole.}
Fix $\rho=\rho_j$. For $x,y\in X$ put
\[
 R_{xy}(z)=\frac{1}{(z-x)(\rho(z)-y)},\qquad
 Q(z)=P_X(z)\prod_{y\in X}(z-\rho^{-1}(y)).
\]
Each $R_{xy}$ lies in $V=\{p/Q:p\in F[z],\ \deg p<2n\}$.
Indeed $1/(\rho(z)-y)$ has linear denominator and numerator of
degree at most one since $\rho(\infty)\notin X$.
Substitute the $f(\bar t)$ term of \eqref{orbit-value} into
\eqref{interp}. Its contribution from $a_y$ to $c_x$ over this
group of pairs is $\Lambda(R_{xy})$, where
\begin{equation}\label{matrix-change}
 \Lambda(R)=\sum_t\tau\left(b_t(\bar\beta_0+\lambda_t)
                 \frac{d_t}{\bar d_t}R(t)\right),\qquad
 b_t=-\frac{P_A(\bar t)}{P_B'(t)} .
\end{equation}
The sum uses one representative per pair. Its partner supplies
the conjugate summand in the trace.

At each $s\in X$ with $\rho(s)\in X$, the polynomial $Q$ has a
double zero. Only $R_{s,\rho(s)}$ cancels both factors. Thus to
implement the weights of this involution it suffices to realize
the functional
\[
 R\longmapsto\sum_{s\in X:\,\rho(s)\in X}
       \lambda_{sj}\frac{(QR)(s)}{(Q R_{s,\rho(s)})(s)} .
\]

\paragraph{Two choices per pair.}
Choose $\alpha\in K\setminus F$ of nonzero trace. One of $\beta_0$
and $1+\beta_0$ works. Then $v=\alpha/\bar\alpha$ is neither $1$ nor
$-1$. On the basis $z^k/Q$, $0\le k<2n$, put
\[
  C_t=\frac{b_t}{Q(t)}(1,t,\ldots,t^{2n-1})^{\mathsf T}.
\]
These columns form an invertible scaled Vandermonde matrix over $K$.
For $d_t=1$ or $\alpha$, the actual column of $\lambda_t$
in \eqref{matrix-change} is respectively
\[
           C_t+\overline{C_t}
       \quad\text{or}\quad
           v C_t+v^{-1}\overline{C_t}.
\]
Since $v\ne v^{-1}$, the pairs $(1,1)$ and $(v,v^{-1})$ are independent over $K$.
Thus $C_t$ lies in the span of the two choices. Replace one column at a time.
If both choices lay in the span of the other columns, so would $C_t$,
contradicting invertibility.

All entries now lie in $F$. Subtract the functional at zero weights
and solve for the $\lambda_t$ over $F$. This realizes any prescribed
functional, in particular the one selecting the double poles.

\paragraph{Cancelling the remaining terms.}
The $\lambda_t f(t)$ terms in \eqref{orbit-value} and the rational
points contribute $\Psi(1/((z-x)(z-y)))$ to the same coefficient,
where now $t$ ranges over all pair representatives and
\[
 \Psi(R)=-\sum_t\tau\left(\frac{\lambda_t P_A(t)}{P_B'(t)}R(t)\right)
         -\sum_{v\in B\cap F}w_v\frac{P_A(v)}{P_B'(v)}R(v).
\]
These fractions have denominator $P_X^2$ and numerator degree below
$2n$. Evaluation at the $2n$ rational points is invertible on this
space by interpolation. Since every $P_A(v)/P_B'(v)$ is nonzero,
we can choose the $w_v$ to make $\Psi$ vanish on the whole space.

Each $a$ determines $f$ on $A$ and $g$ on $B$. The latter values respect
conjugation, so their unique interpolant lies in $F[z]$. This gives exactly
one $Z$ and $c=Ma$. Each auxiliary row imposes one nonzero homogeneous
$F$-linear condition. Enumeration, interpolation and linear algebra take time $\poly(q)$.
\end{proof}

\Needspace{9\baselineskip}
\paragraph{Parameters of the six-switch example.}\leavevmode
\phantomsection\label{six-parameters}%
Use $\alpha^{10}=\alpha^3+1$, $\beta^2+\beta=\alpha^7$,
$\bar v=v^P$, $\beta_0=\bar\beta=\beta+1$.
To obtain $Z=f+\beta g$, scale the target by $\beta\bar\beta$
and divide the interpolant $g_0+\bar\beta f$ and auxiliary lines by
$\bar\beta$ before squaring. Thus $g=g_0/(\beta\bar\beta)$
and $c_x=g(x)/P_B(x)$.

Number $a+\beta b$ by $a+1024b$ in binary with constant terms low.
Use $A=\{0,\ldots,29\}$, $B\cap F=\{30,\ldots,35\}$.
For $h=1,\alpha$ take the six smallest $t=a+\beta h$ with $t<\bar t$.
Set $d_t=1$ for each group's first three, $\beta$ for its last three.
Use $\lambda_t$ values $(1014,998,354,703,461,653)$ and
$(508,305,33,851,785,335)$ respectively, and weights
$w_v=843,1014,853,637,277,180$ in order on $B\cap F$.

Here $n=3$, $G=2$, $\ell=30$ and $(4\ell-2)m=1180$.
The checks at $(31337r+27183)\bmod 2^{20}$, $0\le r\le1180$ except $r=1179$,
form a basis of the external checks on $\mathcal U$.
Use the first six in order as $B_1$ and the remaining 1174 as $B_0$.

For each unit vector $u$, solve $a=0$, $B_0=0$, $B_1=u$ for $W_u\in\mathcal U$.
To read a column of $\Phi$ on p.~\pageref{gate}, compute
$c_0(W_u)=\sqrt{W_u(0)}/(\beta P_B(0))\in F$. Take the square root first. The quotient must have zero $\beta$-coordinate.
In switch order the quotient codes are $673,343,368,574,277,914$.
Modulo $64$ these give $33,23,48,62,21,18$, the columns of $\Phi$.

At $r=1179$ evaluate \eqref{external} directly on $W_u$, without a square root.
This gives $(0,1,1,1,1,0)$ at address $273346$. Adding $U_a$ changes none of these checks.
The columns of $\Phi$ are independent, so $(a,\pi c,B_0)$ gives coordinates as in Lemma~\ref{controls}.

For fixed $x,y,i,j$, half the truth tables give $z=1$. Thus 128 of the 256 program--input pairs are accepted.
For fixed $f$, the four programs realizing $z=f(x,y)$ correspond to the four shifts $(i,j)$.
Put $(r,s)=(1+i,1+j)$. Then $E_{273346}=i+t_{11}=1+r+f(r,s)$.
Imposing zero retains one program per pair $(r,s)$ with $f(r,s)\ne r$.
Eight functions qualify at each pair, so $4\cdot8=32$ programs survive, realizing every function except $z=x$.

For the original table, 25 forced zeros raise the cap from $89$ to $\D(2^{20})=114$ by Lemma~\ref{padding}.

\Needspace{20\baselineskip}
\subsection{Affine neighbors in any characteristic}\label{affine}
To reuse sites across levels we need to read addresses of the form
$e-\xi x$. We implement these reads using the involutions of Lemma~\ref{transfer}.
For $X\subset F$ one can include terms at $e-\xi x$ for fixed
$\xi\in F^\times$ and $e\in\Omega\subseteq F$, provided the sets
$\xi^iX$ for $0\le i\le3$ are pairwise disjoint.
Discard all terms outside the \emph{original} $X$ before adding sites.
This removes $e=0$ in characteristic two. For each of the $r$ sites
with affine terms add the two intermediate sites on
\[
 x\xrightarrow{\mu_x/z}u_x=\mu_x/x
  \xrightarrow{\xi\mu_x/z}\xi x\xrightarrow{e-z}e-\xi x .
\]
Here $0\notin X$. Use $\mu_x=1$ unless $1/x\in X\cup\xi X$, when
$\mu_x=\xi^2$ puts $u_x$ in $\xi^2X\cup\xi^3X$. Each choice is injective.
A collision $1/x=\xi^2/y$ would give $y\in X\cap\xi^2X$.

Require $a=c$ at new sites. At $\xi x$ read the weighted affine
sum, at $u_x$ copy $a_{\xi x}$, and at $x$ add $a_{u_x}$ to the
original reading. This order gives a unique extension of every $a$.
Apply Lemma~\ref{transfer} with $n'=n+2r$, $G'\le G+4+|\Omega|$
involutions, $\ell=(4G'+2)n'$ and $P\ge4\ell$.
At each new site $a=c$ imposes one nonzero homogeneous $F$-linear
condition. Thus the $2r$ new sites count among the $2\ell-n$ auxiliary
rows, as required in \S\ref{sec:control}.

\Needspace{10\baselineskip}
\section{Packing a universal circuit into the table}\label{sec:logic}
A separate site for each gate of the universal circuit would cost a logarithmic
factor in the degree. We pack blocks from different levels into one site by
giving them the same two child sites.
\begin{lemma}[Universal circuit]\label{universal}
For $s\ge2$ there is a Boolean circuit $V_s(\sigma,x)$ of size $O(s\log s)$
with $s$ data inputs $x$ and $O(s\log s)$ program bits $\sigma$. Every $n$-input
circuit of size at most $s$ has a program realizing it on the first
$n$ data bits and requiring zeros on the rest. Construction and
programming take deterministic polynomial time. For every fixed $\sigma$,
the function $V_s(\sigma,\cdot)$ has a circuit of size $O(s)$.
\end{lemma}

\begin{proof}
Following Valiant~\cite{uc}, program both gates and wires.
Take $s$ data blocks, then $s+1$ programmable gates. Pad with constant-zero gates to
$w=2^d$ blocks, the least power of two above $2s$. Give each programmable
gate four truth table bits and each input a flag $p_i$ and a mask $\epsilon_i$.
With $\widehat x_i=x_i\oplus\epsilon_i$ and $o$ the output of the last programmable gate, set
$V_s(\sigma,x)=o\land\bigwedge_{i=1}^s(\neg p_i\lor\neg\widehat x_i)$.

\paragraph{Successive uses.}
Each block has four source-return pairs $(S,R)$. A data block starts with source $\widehat x_i$.
In a gate block the first two sources copy the arguments, $S_A=R_A$ and $S_B=R_B$. The third, $S_O$, gives the output.
Padding sets $S_O=0$ but keeps both copies. Spare sources are zero.

In topological order link each producer to its uses in argument order,
e.g.\ $i\to A_1\to B_1\to A_4$. Each arrow copies a source to a return.
This is a \emph{forward partial matching}. Each source sends and each return
receives at most once, strictly forward. Ignore unused arguments, zero spare
gates, copy the output at the last programmable gate and set $p_i=[i>n]$.

\paragraph{Two swaps and a local wire.}
Number positions from zero. In a leaf (one block) the four returns
use $0,1,2,2$ control bits, respectively. At $R_j$ a code $h$ with
$1\le h\le j$ selects $S_{h-1}$. All other codes give zero.
With $W>1$ blocks, give pair $2i,2i+1$ position $i$ in each of two
child networks of $W/2$ blocks. Write $\widehat S_i^c,\widehat R_i^c$
for the source and return in child $c\in\bit$, each XORed with its own
mask bit in $\sigma$. Per pair, three bits $\lambda,\rho,\tau$ swap sources,
swap returns and enable the local wire, respectively (cf.~\cite[Fig.~2]{switches}).
\[
 \widehat S_i^c=S_{2i+(c\oplus\lambda)},\qquad
 R_{2i}=\widehat R_i^\rho,\qquad
 R_{2i+1}=
 \begin{cases}
 S_{2i}&\tau=1,\\
 \widehat R_i^{1\oplus\rho}&\tau=0.
 \end{cases}
\]
\paragraph{Programming the wires.}
Set all masks to zero and $\tau=1$ exactly for within-pair arrows.
The others form a bipartite multigraph of maximum degree two on sending
and receiving pairs. Alternate colors $0,1$ on paths and even cycles,
as in Bene\v{s} routing~\cite[Theorem~3]{routing}. Two parallel edges take different colors.

Each color gives a forward partial matching in its child. At each pair
the assignments from sources to colors and from colors to returns are
partial permutations. Extend both to permutations to obtain $\lambda,\rho$.
A local arrow overwrites only an unclaimed return. With masks zero,
unmatched returns get zero in the leaves and, inductively, from unused child returns.
\paragraph{Every return uses only earlier sources.}
Treat a network's sources as inputs. Even with variable controls,
a path from $S_j$ to $R_i$ requires $j<i$. With the program fixed, $R_i$
is a constant or one such bit, possibly complemented. This holds in a leaf.
In each child the return at $i$ uses only child sources at $j<i$. Those
come from parent positions $2j,2j+1<2i$. Only $R_{2i+1}$ may also use
$S_{2i}$. Swaps and masks preserve both properties.

At the root, compute each return before its source, in position order.
The arguments precede their gate output. Once the root sources are known,
the send equations fix all sources from the top down, then the returns
are fixed from the leaves up, including unused signals.
Substituting the literals and constants leaves $O(s)$ gates
for a fixed program. The full circuit uses $O(w)$ gates per level,
$O(w\log w)$ in total. Construction and programming take polynomial time.
\end{proof}

\begin{proof}[Proof of Theorem~\ref{main}]
Apply Theorem~\ref{single} to $V_s$ with all its inputs free.
Its size $S=O(s\log s)$ gives $CS\log q=O(s\log s\log q)$.
For each program bit open only the list with its chosen label.
The bijection restricts to the inputs accepted with that program.
\end{proof}

\subsection{Reusing addresses across levels}\label{placement}
At depth $j$, label a block by the $d-j$ bits of its index within its
network, least significant first, followed by the $j$ colors from the root.
Every $d$-bit word occurs once per level. Passing to child $c$ drops the
first bit $a$ and appends $c$. For pair $r\in\bit$ within a block the rule is
\[
  \underbrace{(j,av,r,c)}_{\text{parent, pair and color}}
  \ \longleftrightarrow\
  \underbrace{(j+1,vc,2a+r)}_{\text{child and position}} .
\]
Indeed, in block $2b+a$ the pair has index $4b+2a+r$. This is a bijection,
so each child position belongs to just one parent.
\begin{center}
\begin{tikzpicture}[x=1cm,y=1cm,font=\small,
 cell/.style={draw=ink!60,rounded corners=2pt,minimum width=1.75cm,
 minimum height=.58cm,inner sep=2pt},
 every node/.style={inner sep=2pt}]
 \node[cell,fill=mist] (x) at (-1.6,0) {$\textcolor{gold}{0}v$};
 \node[cell,fill=mist] (y) at (1.6,0) {$\textcolor{teal}{1}v$};
 \node[anchor=east,text=ink] at (-2.85,0) {Level $j$};
 \node[anchor=east,text=ink] at (-2.85,-1.45) {Level $j+1$};
 \node[anchor=east,text=ink] at (-2.85,-2.00) {block $b$};
 \node[text=ink] at (-1.6,.57) {block $2b$};
 \node[text=ink] at (1.6,.57) {block $2b+1$};
 \foreach \x/\b in {-1.6/0,1.6/1}{
   \draw[ink!60,rounded corners=2pt] (\x-.875,-1.16) rectangle (\x+.875,-1.74);
   \draw[ink!45] (\x,-1.16)--(\x,-1.74);
   \node[text=gold] at (\x-.44,-1.45) {$0,1$};
   \node[text=teal] at (\x+.44,-1.45) {$2,3$};
   \node at (\x,-2.00) {word $v\b$};
   \draw[thick,gold] (x.south)--(\x-.44,-1.15);
   \draw[thick,teal] (y.south)--(\x+.44,-1.15);
 }
 \draw[ink!30] (3.05,.24)--(3.05,-2.14);
\node[anchor=west,text=ink,font=\small\bfseries] at (3.36,.40) {Pair $6,7$ in block $1$};
 \node[anchor=west] at (3.36,-.10) {$a=r=1$, hence position $3$ in each child.};
 \node[anchor=west] at (3.36,-.67) {With $(\lambda,\rho,\tau)=(0,1,1)$ the pair checks};
 \node[anchor=west] at (3.36,-1.30) {$\widehat S_3^0=S_6,\quad\widehat S_3^1=S_7,$};
 \node[anchor=west] at (3.36,-1.88) {$R_6=\widehat R_3^1,\quad R_7=S_6.$};
\end{tikzpicture}
\end{center}
\paragraph{Addresses.}
Use one site per word and residue $t=j\bmod R$, with $R=64$ to fit both
child records and controls. Level $j$ uses slot $\lfloor j/R\rfloor$ among $L_0=1+\lfloor d/R\rfloor$ slots.
All nonleaves there read the same two sites at $t'=(t+1)\bmod R$ in the slot for $j+1$.

Since $2^d=O(s)$, increasing $C$ gives $m\ge d+27$.
Choose $\alpha$ of degree $m$ in $F=\F_{2^m}$ and put
$[b_1\cdots b_k]=\sum_i b_i\alpha^{k-i}$. With six bits for $t$ set
$A_t=\alpha^{d+8}+\alpha^d[t]$ and $x_t(z)=A_t+[z]$ for a $d$-bit word $z$.
Shifting the word gives
\[
 x_{t'}(vc)-\alpha x_t(av)=A_{t'}-\alpha A_t-a\alpha^d+c .
\]
Only $t,a,c$ affect this offset. At each root data block $x$ put a private input
at $y=x+\alpha^{d+6}$ and an optional check at $y+\eta$, $\eta=\alpha^{d+7}$.
These two marker bits distinguish the three types. Use translations for
inputs and checks. For the set $X$ of all these sites, $\alpha^i X$ has
high bit $d+8+i$ for $0\le i\le3$, so \S\ref{affine} supplies both child
reads.

\begin{proof}[Constructions for Theorem~\ref{sharp}]
The $Rw$ block sites, private inputs and auxiliary sites of \S\ref{affine}
use $O(s)$ sites and $O(1)$ maps. Thus $\ell=O(s)$ and $P\ge4\ell$
for large enough $C$.

\paragraph{Records.}
Number bits from zero in the basis $1,\alpha,\ldots,\alpha^{m-1}$.
Store four sources and four returns per block in the low $8L_0$ bits of $a_x$.
Zero all other bits, including absent slots. For singleton input labels use
$a_y=x_i$, $c_y=0$ and a zero row of $M$. Give the two child strings and
the private input weights $1,\alpha^{8L_0},\alpha^{16L_0}$ respectively,
all others zero. This partitions the low bits of $c_x$ as follows.
\[
 \underbrace{8L_0+8L_0}_{\text{children}}+
 \underbrace{1}_{\text{input}}+
 \underbrace{6L_0}_{\text{routing}}+
 \underbrace{4}_{\text{root controls}}
 =22L_0+5\le d+27\le m .
\]
For these records both control fields of $(Ma)_x$ are zero.
Each block checks its own returns and, at a nonleaf, the sources at
its two positions in each child. Root blocks check their sources too.
Use the same input reading for the source and padding test. Require
$o=1$.
\paragraph{A fixed circuit.}
Hardwire the controls with masks zero. Label the $n$ inputs and zero the rest.
Since $c=Ma$, Lemma~\ref{universal} fixes all records and Lemma~\ref{transfer} gives one $Z$ per accepting input.
For $2\ell$ rows at cap $\ell-1$, Lemma~\ref{padding} needs $k\ge\ell-1$ and $q-k\ge\ell+1$.

\paragraph{A universal table.}
Take the private inputs as $D$ in Lemma~\ref{controls}.
In the second readings select controls in their fields and each mask at
the bit it modifies in the parent's reading. Each nonleaf uses six controls
and the eight source and return bits in its halves of both child records,
even when a local wire overrides a return. A leaf uses $0+1+2+2=5$ controls.
Each programmable gate adds four bits for $S_O=t_{R_A,R_B}$. A root data block adds $p_i$ in
the root control field and $\epsilon_i$ at bit $16L_0$, the input itself.

The bijection in \S\ref{placement} makes these coordinates distinct. Let $\pi$ select them
in program order. With $w$ blocks per level this gives
\[
 b=(14d+5)w+4(s+1)+2s \quad\text{switches}.
\]
In \eqref{eq:offset}, $\Phi u$ sets the controls and masks the other selected bits.
Each child source has one parent, which constrains its masked value.
In the figure, $\widehat S_3^1=S_7$ with mask one fixes $S_3^1=S_7\oplus1$.
Take this pair at level 63 with $d=64$. In slot 1 at residue zero, child~0
with leaf selector $h=3$ enforces $R_3^0=S_2^0$. The local wire $R_7=S_6$
bypasses this return, but its value is still fixed.
Thus the lists enforce the equations of Lemma~\ref{universal} with $\sigma=\Phi u$, giving
\[
                    U_s(u,x)=V_s(\Phi u,x).
\]
For each $u,x$ the equations fix $a$. Lemma~\ref{controls} then fixes $U$, including
the unselected bits of $c$. It fits exactly when the output and padding tests pass.
The data rows recover $x$. For fixed $u$ the size is $O(s)$ by Lemma~\ref{universal}.
Compile by taking $u=\Phi^{-1}\sigma$ for the zero-mask program.
\paragraph{When the trace checks fit.}
By Lemma~\ref{padding}, $2\ell+(4\ell-|D|)m$ tests at cap $3\ell-1$ need
$k\ge3\ell-1$ and $q-k\ge(4\ell-|D|)m-\ell+1$.
The first follows from $k\ge Cs$. For the second, $q-k\ge C_0s\log q$ suffices.
If $k\le q/2$, this follows from $\log q\le P$ and $P\ge Cs$.
If $P\le A s\log s$ for fixed $A$, then $\log q=O(\log s)$, so $q-k\ge Cs\log s$ suffices.

The lift can cost too much when $m/\log s\to\infty$. Adding $P_TH$, $\deg H<\ell$,
preserves $U$ on $T$. To avoid a second solution for an accepting input, the retained
checks \eqref{external} need rank $2m\ell$ on these variations. Thus $q-k\ge(2m-1)\ell+1$ by Lemma~\ref{padding}.

\paragraph{More sites for fewer checks.}
For $k>q/2$ and $P>A s\log s$, use the fixed construction for $V_s$.
Recompute $d,L_0,\ell$ for $S=|V_s|=O(s\log s)$ and zero all inputs outside $(\sigma,x)$.

At each private program site $y$ replace the list by a switch fixing only
the low bit of $a_y$, a nonzero binary
linear functional of the symbol. The zero row gives $c_y=0$. Include $y+\eta$
before adding affine neighbors. There require first reading zero and
second reading $a_y\in\{0,1\}$ by translation with weight one. This
determines both symbols and gives $U_s(\sigma,x)=V_s(\sigma,x)$ with
the same fixed-program bound.

Now $\ell=O(s\log s)$. Choose $A$ so $P\ge4\ell$ and $k\ge\ell-1$,
then $C$ for $q-k\ge\ell+1$ and the earlier regime. Scaling preserves hyperplanes.
All lists and maps use deterministic time $\poly(q)$.
\end{proof}

\Needspace{12\baselineskip}

\section{Matching bounds on field size}\label{sec:cost}
\begin{proof}[Proof of Theorem~\ref{opt}]
For the first two upper bounds take the first power of four above
$As^2\log s$. For large $A$ we have $\D(q)\ge Cs$ and
$q-\D(q)\ge Cs\log s$, so Theorem~\ref{sharp} applies.
For singleton switches use a separate table for $V_s$ of
Lemma~\ref{universal}, of size $S=O(s\log s)$, at cost
$O(S^2\log S)$. Turn its program rows into switches. The bijection
restricts to each $\sigma$ and the lemma gives size $O(s)$ for
$V_s(\sigma,\cdot)$.

For the converse, $k+1$ rows determine a polynomial of degree at most $k$.
Thus a family using at most $w_x$ symbols on each row $x\in I$
has size at most $q^{\max\{0,k+1-|I|\}}\prod_{x\in I}w_x$,
completing $I$ to $k+1$ rows if needed.

For a separate table take OR on $n=\lfloor(s+1)/2\rfloor$ bits, $s\ge3$.
With at most $H$ symbols per data label, any $k+1$ data rows give
$2^n-1\le(2H)^{k+1}$, automatic if $k\ge n$.
Thus $k\ge n-1$ for $H=1$, and $k=\Omega_H(s)$ for fixed $H$.
Now $q\ge n$ and $q>4k^2\log q$ give $q=\Omega_H(s^2\log s)$.

\paragraph{Programs accepting zero.}
We allow data lists of any size in universal tables.
For large $s$ put $t=\lceil\log s\rceil$, $L=\lfloor s/(t+4)\rfloor$
and $w=\lfloor L/t\rfloor$. Use $L$ selector inputs and $t$ groups of $w$ data bits.
For each selector independently pick one bit per group.
Reject exactly when a selector and all its chosen bits are one.
From $a=1$, use $t$ AND gates per selector for this conjunction $v$
and one gate to set $a$ to $a\land\neg v$.
The size is $L+tw+1+L(t+1)\le L(t+4)\le s$ since $tw\le L$ and $L\ge1$.

To distinguish two rules, pick a selector where they differ. Set only
that selector and the bits chosen for it by the first rule to one.
Only the first rule rejects. Thus $M=w^{Lt}$ functions are distinct. Since $Lt\sim s$ and $w\sim s/(\log s)^2$,
\begin{equation}\label{eq:cost}
 \log M=Lt\log w=(1-o(1))s\log s .
\end{equation}
Take one program per function. All accept $0^s$, so $b\ge\log M$.
Disjoint switch lists give $M$ distinct polynomials, hence $M\le q^{k+1}$. At $k=\D(q)$ we get $s\log s=O(\log M)=O(\sqrt{q\log q})$.
This forces $q=\Omega(s^2\log s)$ since $\log q=O(\log s)$ whenever $q\le s^2\log s$.

Order switches by the sizes of their unions of lists,
$h_1\le\cdots\le h_b$. If $k<b$ then
$M\le\prod_{i=1}^{k+1}h_i\le h_{k+1}^{k+1}$.
With at most $H$ symbols per switch label,
$k+1\ge\log M/\log(2H)$, also true for $k\ge b$.
At $k=\D(q)$ use $q\ge s$, $k+1\le2k$ for large $s$ to get
$q=\Omega(s^2\log^3s/\log^2(2H))$ even for growing $H$.
For $H=1$ we get $q\ge(8-o(1))s^2\log^3s$ by
$\log q\ge(2-o(1))\log s$.
\end{proof}

\begin{proof}[Necessity in Theorem~\ref{sharp}]
Put $r=q-k-1$. Polynomials of degree at most $k$ supported on
the switches form a space $V$ of dimension $\max\{0,b-r\}$ over $K$,
by vanishing at $q-b$ addresses. Add any $g\in V$ to a solution for
$0^s$. The translate fits some program by coverage, with the same input.
Uniqueness requires distinct programs for distinct translates, so
$q^{\max\{0,b-r\}}\le2^b$ and $r\ge b(1-1/\log q)$.
Use $q\ge s$ and $b\ge\log M$ in \eqref{eq:cost}.

For binary affine hyperplanes the linear parts of the switch
labels give $L:V\to\F_2^b$, injective by the same uniqueness.
Translation by $g$ bijects solutions for $u$ with those for
$u+L(g)$ preserving inputs. Programs in one coset thus accept
identical inputs, so $\log M\le b-\max\{0,b-r\}\log q\le r$.
For the role of coverage see Section~\ref{sec:limits}.
\end{proof}

\subsection{Counting the available symbols}
For $k=O(s)$, $b\ge\log M>k$ eventually. All but at most $k$ switches
have width at least $h_{k+1}\ge M^{1/(k+1)}=s^{\Omega(1)}$.
Let $R_0$ be the product of the $s$ zero-label data list sizes.
Then $M\le R_0 q^{\max\{0,k+1-s\}}$. Thus $R_0<M$ implies
$d=k+1-s>0$ and $d\log q\ge\log M-\log R_0$.

If $\log R_0=o(s\log s)$, as for uniformly subpolynomial lists, this gives
$q\ge(18-o(1))s^2\log s$ at $k=\D(q)$.
We may assume $q\le s^2\log^2s$. Then $M\le q^{k+1}$ gives
$k=\Omega(s)$, so $\log q\sim2\log s$ and $k\ge(3/2-o(1))s$.
Whenever $1\le d=k+1-s\le b$, the data rows and the first $d$
switches determine the polynomial. This gives
$M\le R_0\prod_{i=1}^d h_i$ and therefore $h_d\ge(M/R_0)^{1/d}$.
For $\log R_0=o(s\log s)$ and $k=O(s)$ this leaves at most $k-s$
switches below width $(M/R_0)^{1/d}=s^{\Omega(1)}$.

At $k=\lceil\sqrt q\rceil$, $M\le q^{k+1}$ gives $q=\Omega(s^2)$
even for arbitrary data lists, sharp for $q=4^m$ by Theorem~\ref{sharp}.

\subsection{Weighting programs and inputs}\label{sec:joint}
Open both lists at every switch. Give label $a\in\bit$ weight $P_{j,a}$
at switch $j$ and $Y_{i,a}$ at data row $i$, including padding.
Put one on other allowed cells and zero elsewhere.
Each surviving graph identifies its program and input. The bijection for
\emph{all} settings, including those never issued by the compiler, gives over any commutative semiring
\begin{equation}\label{eq:joint}
 \NW_{q,k}(X(P,Y))=
 \sum_u\Bigl(\prod_j P_{j,u_j}\Bigr)
       \sum_{x:U_s(u,x)=1}\prod_{i=1}^{s}Y_{i,x_i}.
\end{equation}
Recover \eqref{eq:identity} by setting $P_{j,a}=[a=(u_{\mathcal C})_j]$
from \eqref{eq:program} and padding weights to one.

In the $\F_{27}$ example weight $\{0,1\}$ in row 2 by $P_0$ and $\{2\}$
by $P_1$. We get
\[
 P_0(Y_{1,0}Y_{2,0}+Y_{1,1}Y_{2,1})
 +P_1(Y_{1,0}Y_{2,1}+Y_{1,1}Y_{2,0}).
\]
Adding $0$ to the second list gives five accepted pairs.
The pairs $(0,00)$ and $(1,00)$ share the zero line. Under this row-by-row
weighting, the shared cell would need $P_0+P_1$, which a projection cannot assign.

Theorem~\ref{sharp} uses one cell per $Y_{i,a}$. In \eqref{eq:joint}
the $M$ programs for $0^s$ give distinct monomials of coefficient one.
Over any coefficient field a projection of $\NW_{q,k}$ onto the joint polynomial needs $M\le q^{k+1}$
since each source monomial contributes at most one term. At $k=\D(q)$ this forces
$q=\Omega(s^2\log s)$ as in the proof of Theorem~\ref{opt}.
The count need not apply to a single $W_{\mathcal C}$.

\paragraph{Prescribed fields.}
For $q=4^m$, $\sqrt q\ge Cs$, $k=q-\lceil Cs\rceil$,
Theorem~\ref{sharp} gives a table for each circuit of size at most $s$.
For large $s$, a universal table with covering switches is impossible
here since it needs $q-k=\Omega(s\log s)$.

At Johnson's cutoff, does $q\ge Cs^2\log s$ suffice for universality
over every prescribed field with arbitrary data lists?
Theorem~\ref{main} gives $Cs^2\log^5s$. Removing $\log q$ from
the degree bound of Theorem~\ref{single} is open even for one
circuit over a prime field. Placement by graph minors
needs $\Omega(N\log N)$ addresses even for some size-$N$ graphs of
Lemma~\ref{logic} when $q=\poly(N)$ (Section~\ref{sec:limits}).

\begin{center}
\begin{tabular}{@{}llr@{}}
\toprule
Where & Result & Page\\
\midrule
Appendix~\ref{sec:range} & A degree range for VNP-completeness & \pageref{sec:range}\\
\S\ref{discussion} & Interpolation at the two extremes & \pageref{discussion}\\
Appendix~\ref{costNW} & Field size for nonnegative projections & \pageref{costNW}\\
\S\ref{sec:directHC} & Hamiltonian cycles with $q=m^{2+o(1)}$ & \pageref{sec:directHC}\\
Appendix~\ref{sec:det} & Deterministic constructions near degree $q$ & \pageref{sec:det}\\
\S\ref{sec:limits} & Limits of the row and graph constructions & \pageref{sec:limits}\\
Appendix~\ref{grids} & A direct proof in fixed characteristic & \pageref{grids}\\
\bottomrule
\end{tabular}
\end{center}

\Needspace{13\baselineskip}
\begingroup\small
\phantomsection\addcontentsline{toc}{section}{Author statements}
\paragraph{Use of generative AI.}
We used generative AI to develop proofs, seek counterexamples,
write verification code and draft and revise the paper.

\paragraph{Verification.}
A Lean~4 formalization covers all 35 numbered results in this paper,
including the universal constructions and the completeness theorems.
The \href{https://github.com/dolonet/science/blob/fad3bc39e9369ed1401ba3b12e6a59c5c5bb8cd0/computer-science/andreev/STATEMENTS.md\#statement-index}{statement index}
links each result to its formal statement and proof and notes where
the arguments differ. For example, the Lean proof of
Corollary~\ref{boolean} uses majority, while the proof here uses
modular counting.
The ancillary files of arXiv~v1 contain an earlier, partial formalization.
Finite checks cover examples, wiring, controls and orbit encodings.

\par\endgroup
\clearpage
\appendix
\titleformat{\section}{\bfseries\Large}{Appendix~\thesection}{.75em}{}
\phantomsection\addcontentsline{toc}{part}{Appendices}
\fancyhead[R]{\footnotesize\itshape Programmable polynomial graphs\enspace$\cdot$\enspace Appendices}

\section{Degrees near the interpolation limit}\label{sec:range}
At $k=q-1$, interpolation gives $\NW_{q,q-1}=\prod_x\sum_y X_{x,y}$.
Just $\lceil q^{1/3}\rceil-1$ linear constraints at $k=q-\lceil q^{1/3}\rceil$
give VNP-completeness.

\begin{theorem}[Degree range for projections]\label{thm:range}
Use either indexing of Corollary~\ref{cor:vnp} and let $0\le k(q)<q$.
Suppose there are constants $A>1$ and $0<\theta<1$ such that
for every sufficiently large $t$ there is a field size $q$ in the
sequence with
\begin{equation}\label{window}
      t\le q\le t^A,\qquad \min\{k(q)+1,q-k(q)\}\ge q^\theta .
\end{equation}
Then
$\NW_{q,k(q)}$ is VNP-complete under nonuniform $p$-projections
over every coefficient field.
\end{theorem}
For fixed $p$ it suffices to meet the degree condition at all large
$q=p^{2^j}$ since these sizes grow by squaring.
Conversely, Proposition~\ref{windows} shows that projecting onto every
large $\HC_m$ with $q=m^{O(1)}$ using nonnegative real constants
requires \eqref{window}.

\begin{proposition}[A bound at each field size]\label{pointwise}
For $0\le k<q$ put
\begin{equation}\label{eq:room}
 B(q,k)=\frac{1}{\log_2 q}
        \min\left\{k,\sqrt q,\frac{q-k}{\log_2 q}\right\}.
\end{equation}
For an absolute $\varepsilon>0$ and all sufficiently large prime powers
$q$, the representation of Theorem~\ref{single} exists whenever
$2\le s\le\varepsilon B(q,k)$. The programmable representation of
Theorem~\ref{main} exists whenever $s\ge2$ and
$(s+2)\log_2(s+2)\le\varepsilon B(q,k)$. The retained addresses may
be chosen nonuniformly. Given these addresses the constructions and
both maps take deterministic polynomial time in $q,s$.
\end{proposition}
\begin{proof}
Apply Lemma~\ref{logic}, starting with Lemma~\ref{universal} for programming.
The comparison graph has size $N=O(\varepsilon B(q,k))$.
For $p=2,3$ use Lemma~\ref{lin:graph}, since $d_h\ge\sqrt q/p$,
$h\le\log q$ and $p$ is bounded.

For $p\ge5$ use the placement and factors of Lemma~\ref{ternary}.
For small $\varepsilon$ the rows $T$ (including the anchor) and cap satisfy
\[
 |T|+D_*=O(N\log q)\le\min\{k,\sqrt q/200,(q-k)/(10\log q)\}.
\]
Sample $a=q-k+D_*-|T|>2(D_*+1)\log q$ independent uniform addresses.
Each $Z$ of degree at most $D_*$ failing $Z(x)/W(x)\in\good$ on more than
$q/3$ rows passes throughout with probability at most $(2/3)^a$.
By the union bound $q^{D_*+1}(2/3)^a<1$, one sample excludes all such
$Z$ for every program. Retain its distinct rows and $T$, at most
$q-k+D_*$ in all. Impose \eqref{localpair} throughout and comparisons
on $T$. After Lemma~\ref{padding} every surviving quotient passes the
root test at least $2q/3$ times, enough for Section~\ref{recover}.
Genuine encodings pass everywhere.
\end{proof}

\paragraph{A quadratic-size cycle test.}
For $\HC_m$, $m\ge2$, supplement the $m^2$ arc bits $z_{uv}$ with a tour
$v_0,\ldots,v_{m-1}$ in $\lceil\log(m+1)\rceil$-bit words, $v_0=1$,
$v_m=v_0$. Sort $(v_j,v_{j+1})$ by source, padding to a power of two
with $(0,0)$. Require padding zeros then sources $1,\ldots,m$.
The destinations have the same multiset by cyclic shift.
For each sorted real pair $(u,a)$ check $z_{uv}=[v=a]$ for all $v$.
A binary prefix tree decodes $a$ into all $m$ indicators in $O(m)$ gates.
Batcher's $O(m\log^2 m)$ comparisons~\cite{batcher} take $O(\log m)$
gates each, giving $O(m^2)$ gates overall. Each cycle has one tour
starting at one. Use the arc weights of Corollary~\ref{cor:vnp}
and unit tour weights.

\begin{proof}[Proof of Theorem~\ref{thm:range}]
Take $t=m^{6/\theta}$, raised to a fixed minimum if needed.
By \eqref{window}, $q=m^{O(1)}$ and
\[
 B(q,k)=\Omega(q^{\min\{\theta,1/2\}}/\log^2 q)
         =\Omega(m^3/\log^2 m).
\]
Apply Proposition~\ref{pointwise} and hardwire its rows.
The membership proof of Corollary~\ref{cor:vnp} works for all $k<q$.
\end{proof}
Each large $q$ meeting the degree condition gives $\HC_m$ for
$m=\lfloor c\sqrt{B(q,k)}\rfloor$ with absolute $c>0$.

\subsection{Lower bounds for bounded-depth circuits}
Potukuchi~\cite[Theorem~3]{potukuchi} treats $\mathrm{AC}^0[\oplus]$
at fixed ratios $k/q\in(0,1)$ and singles out ratios of order $1/\log q$.
\begin{corollary}[Modular gates]\label{boolean}
Fix a depth $d$, a prime $\ell$ and $0<\theta<1$. If
$\min\{k+1,q-k\}\ge q^\theta$, then for all sufficiently large prime
powers $q$ any depth-$d$ circuit deciding existence on the $q^2$ cells
with unbounded fan-in AND, OR and $\mathrm{MOD}_\ell$ gates and unary
NOT gates has size at least $\exp(q^\eta)$ for some $\eta=\eta(d,\ell,\theta)>0$.
Taking $\theta=1/3$ and $\ell=2$ gives the XOR bound at $k=\D(q)$ and
$k=\lfloor q/\log_2 q\rfloor$.
\end{corollary}
\begin{proof}
Take $r=3$ if $\ell=2$ and $r=2$ otherwise. A running residue tests
$\mathrm{MOD}_r$ in linear size. Use Proposition~\ref{pointwise} with
$n=\lfloor cB(q,k)\rfloor$ bits for small $c>0$.
Replace labels $1,0$ in data row $i$ by $z_i,\neg z_i$ respectively,
other allowed cells by one and forbidden cells by zero. Only graphs
reading $z$ survive, so existence tests $\mathrm{MOD}_r(z)$.
Apply Smolensky's bound~\cite{smolensky} at $n\ge q^{\Omega(1)}$
with one extra layer of negations.
\end{proof}

\paragraph{Without readout.}
Allow $0,1$ and at most $H$ copies of each signed literal per table.
Require existence exactly when $\exists w\,\mathcal C(z,w)=1$.
At $k=\D(q)$ the worst-case minimum field size for $|\mathcal C|\le s$
is $\Theta_H(s^2\log s)$ for fixed $H\ge1$. The separate tables of
Theorem~\ref{opt} use each sign once by substituting only in the $z$
rows, retaining one polynomial per accepting witness.

Conversely, test even parity in linear size. Choose one graph per even
$n$-bit input. It uses a literal of every bit since a missing bit could be
flipped, hence determines the input. For $k<n$ mark one such cell for
each of the first $k+1$ bits. Interpolation at these distinct rows determines
the polynomial, giving
$2^{n-1}\le(2H)^{k+1}$, immediate also for $k\ge n$. Hence $k\ge n-2$
for $H=1$ and $k=\Omega_H(n)$ in general, so $q=\Omega_H(n^2\log n)$.

\subsection{Degrees at the two extremes}\label{discussion}
If $k+1=q^{o(1)}$ throughout and $q=\poly(m)$, the $q^{k+1}=\exp(m^{o(1)})$
monomials cannot project onto $(m-1)!$ cycle monomials.

At the other end, put $r=q-k-1$. Let $h_x$ list the $r$ coefficients
above degree $k$ of the Lagrange basis polynomial at $x$.
The values $y_x$ fit the cap exactly when $\sum_x y_xh_x=0$.
In any row order the partial sum is the \emph{state}.
At a fixed cut equal states admit identical suffixes, even under fixed lists.
Start with weight one at zero. At row $x$ add $y h_x$ for each choice $y$,
multiply by $X_{x,y}$ and sum incoming weights per state~\cite{wolf}.
The final weight at zero gives $\NW_{q,k}$ in $O(q^{r+2})$ operations
($q$ rows and choices, $q^r$ states), hence VP for bounded $r$.
Reductions can skip infinitely many easy indices.

For $k=q-2$ the values must sum to zero since each leading coefficient
is $-1$ by $(z^q-z)'=-1$. Over $\F_5$ allow $\{-1\}$ in one row and
$\{0,1\}$ elsewhere. Exactly one of the four bits is one. Any bijection
with two-bit strings splits the solutions two against two for each bit.
No row does.

\section{Field size under projections}\label{costNW}

\subsection{Nonnegative projections of weighted verifiers}
At $k=q-\lceil q^{1/3}\rceil$ the optimum below is $s^{3+o(1)}$.

\begin{proposition}[Nonnegative projections]\label{nonneg}
Fix either indexing of Corollary~\ref{cor:vnp} and $0\le k(q)<q$.
Let $Q(s)$ be the least field size $q$ in the sequence for which every
$W_{\mathcal C}$ with $|\mathcal C|\le s$ is a projection of
$\NW_{q,k(q)}$ by variables and nonnegative real constants.
Each circuit may use its own projection. If
$\min\{k+1,q-k\}=q^{\alpha+o(1)}$ for some $0<\alpha\le1/2$, then
\[
                         Q(s)=s^{1/\alpha+o(1)} .
\]
\end{proposition}
\begin{proof}
Take $q\asymp s^{1/\alpha+\eta}$ in the sequence for fixed $\eta>0$.
Then $B(q,k)=s^{1+\alpha\eta+o(1)}$ since $\alpha\le1/2$ and logarithms
cost $s^{o(1)}$. Apply Proposition~\ref{pointwise} with constants zero and one.

\paragraph{Cutting a monomial.}
By nonnegativity every graph of nonzero weight gives a target monomial.
For a homogeneous target of degree $d$ fix a row order and cut after
the $j$th variable, $1\le j<d$. Record the last row $t$ of the prefix
and the state $\sum_{x\preceq t}y_x h_x$ from \S\ref{discussion}.
There are at most $q\,q^{q-k-1}=q^{q-k}$ records. Within one record
two graphs $f,g$ can exchange suffixes. Indeed, let $L_f$ interpolate
the prefix of $f$ followed by zeros. Equal states say precisely that
$\deg(L_f-L_g)\le k$. Then $g+L_f-L_g$ fits the cap and takes its
entries from the two graphs, so its weight is nonzero.
Nonnegativity keeps the resulting monomial in the target.

\paragraph{Forcing agreement across a cut.}
We combine this code constraint~\cite{wolf} with overlapping blocks
inspired by~\cite{kpr}. For a positive multiple $v$ of six, form $v$
blocks from $[v]$. Start block $i$ with $i$ and add six independent
uniform indices with replacement. Some choice makes every $v/2$ blocks
cover at least $2v/3$ indices. Failure puts all blocks indexed by $I$
inside $J$ for some $I\subseteq J\subseteq[v]$ of sizes $v/2,2v/3$.
The union bound is $3^v(2/3)^{3v}=(8/9)^v<1$.

Write $B_i(b)$ for block $i$ of $b\in\bit^v$. A circuit of size at most
$Cv$ requires exactly one input $z_{i,u}=1$ per block among $u\in\bit^7$.
In the selected strings check each occurrence of index $j$ against
the first bit in block $j$. Weights $1,Y_{i,u}$ on $0,1$ give
$\sum_b\prod_i Y_{i,B_i(b)}$ by \eqref{eq:identity}.
First bits distinguish all $2^v$ monomials. Each graph contributes
at most one, so $2^v\le q^{k+1}$.

Cut after $v/2$ variables. Within a record, any prefix can precede a fixed
suffix. Every block occurs once, so the set of prefix block indices is fixed.
Each half covers at least $2v/3$ bit indices. The two halves share at least
$v/3$ bits, whose values must agree under every exchange. Hence
\[
 2^v\le q^{q-k}2^{2v/3},\qquad \min\{k+1,q-k\}\log q\ge v/3 .
\]
Taking $v=\Theta(s)$ with $Cv\le s$ forces $q\to\infty$ and
$q\ge s^{1/\alpha-o(1)}$.
\end{proof}

\subsection{Frequency of suitable degrees}
\begin{proposition}[A criterion for nonnegative projections]\label{windows}
Under either indexing of Corollary~\ref{cor:vnp}, the following are
equivalent. Projections here use variables and nonnegative real constants.
\begin{enumerate}
\renewcommand{\labelenumi}{(\roman{enumi})}
\setlength{\itemsep}{1pt}
\item Condition \eqref{window} holds for some $A>1,\theta>0$ and all
sufficiently large $t$.
\item For every large $s$ some $q\le s^{O(1)}$ permits a separate
projection of $\NW_{q,k(q)}$ onto each $W_{\mathcal C}$ with $|\mathcal C|\le s$.
\item For every large $m$ some $q\le m^{O(1)}$ permits a projection
of $\NW_{q,k(q)}$ onto $\HC_m$.
\end{enumerate}
\end{proposition}
\begin{proof}
For (i)$\Rightarrow$(ii) use $t=s^D$ with $D\min\{\theta,1/2\}>1$.
Then $B(q,k)>s/\varepsilon$ for large $s$, so apply
Proposition~\ref{pointwise} and \eqref{eq:identity}. For (ii)$\Rightarrow$(iii)
apply (ii) to the cycle verifier of Corollary~\ref{cor:vnp} and set
$Y_{e,0}=1$, $Y_{e,1}=X_e$. This uses only variables and nonnegative constants.

For (iii)$\Rightarrow$(i), let $\HC_m$ use $q\le m^a$, $a>1$ fixed.
Degree gives $q\ge m$ and support gives $(k+1)\log q\ge\log((m-1)!)$.
Cut after $j=\lfloor m/2\rfloor$ arcs as above. Fix a suffix in one
record. Its $m-j$ arcs form $j$ directed paths including isolated
vertices, being a proper subset of a tour. A prefix joins them in a
cyclic order determining its arcs, giving at most $(j-1)!$ prefix
monomials. Similarly a fixed prefix allows at most $(m-j-1)!$ suffix
monomials. Since all exchanges work,
\[
 q^{q-k}\ge\frac{(m-1)!}{(j-1)!(m-j-1)!}=\frac{j(m-j)}m\binom mj .
\]
Hence $\min\{k+1,q-k\}\ge c\,m/\log m\ge q^{1/(2a)}$ for large $m$.
Take $m=\lceil t\rceil$, $A=a+1$ in \eqref{window}.
\end{proof}

For instance, take $k=\D(q)$ at $q=p^{j!}$ and $k=q-1$ elsewhere.
From $t=q+1$ the next useful size is $q^{j+1}$, violating
\eqref{window} for every fixed $A$ as $j$ grows.
The obstruction uses nonnegativity in the exchange.

\Needspace{12\baselineskip}
\subsection{A direct projection onto Hamiltonian cycles}\label{sec:directHC}
Two readings let us weight each tour step directly, saving the $M^2$
arc bits of Corollary~\ref{cor:vnp}.
\begin{proposition}\label{prop:directHC}
Fix a coefficient field. For $M\ge2$ let $Q_{\HC}(M)$ be the least prime power $q$ such that $\HC_M$
is a projection of $\NW_{q,\D(q)}$. Then
\[
 (2-o(1))M^2\log M\ \le\ Q_{\HC}(M)\ \le\ O(M^2\log^5 M).
\]
In particular $Q_{\HC}(M)=M^{2+o(1)}$. The upper bound uses a
power of four and only variables, zero and one.
\end{proposition}
\begin{proof}
Counting monomials gives
\[
 (1-o(1))M\log M=\log((M-1)!)\le(\D(q)+1)\log q
 \le\tfrac12\sqrt{q\log q}+\log q .
\]
For $q\le M^2\log^2 M$ use $\log q\le(2+o(1))\log M$.
Larger $q$ already meet the bound.

Take $q=P^2=4^m$, $d=\lceil\log M\rceil$, $w=2^d$.
Lemma~\ref{transfer} lets each site compare a stored word in $\F_P$
with an XOR of others by any relation. One binary shift will supply
neighbors for both the tour and the sorting network.

\paragraph{Weighting consecutive cities.}
Store the tour $v_0,\ldots,v_{M-1}$ at distinct $d$-bit positions
$i_0,\ldots,i_{M-1}$. Each city in $[M]$ uses $d+1$ bits.
Set $v_0=1$, pad to $w$ positions with zeros and check that sorting
gives $w-M$ zeros followed by $1,\ldots,M$.

Arrange that $i_j$ is obtained from $i_{j+1}$ by dropping the high bit
and appending a low bit. Take $M$ consecutive words in reverse order
from a shift cycle on $d$-bit words. For any length $b\ge1$ such a cycle
is an Euler tour on $(b-1)$-bit words with edges from prefix to suffix
of each $b$-bit word. Both degrees are two and appending target bits
gives connectivity.

For $j<M-1$, read $v_{j+1}$ at $i_j$ and assign $X_{v_j,v_{j+1}}$,
checking both cities in $[M]$. At $i_{M-1}$ assign $X_{v_{M-1},1}$
without a read. Weight other allowed cells by one and forbidden cells by zero.
For $M=3$ take positions $(11,01,00)$. Tour $(1,3,2)$ gives $(2,3,0,1)$ in
address order, reads $3,2$ and contributes $X_{13}X_{32}X_{21}$.

\paragraph{Sorting.}
To sort two inputs $a,b$ use outputs $c,c'\in\{0,\ldots,M\}$ and
respective helpers $z,0$. Add in $\F_P$ and order as integers.
\begin{center}
\begin{tabular}{@{}ccl@{}}
\toprule
Stored & Read & Test\\
\midrule
$c$ & $c'$ & first at most second\\
$c'$ & $a+b+c$ & equal\\
$z$ & $b+c$ & at least one zero\\
$0$ & $z+a+c$ & both zero\\
\bottomrule
\end{tabular}
\end{center}
Read from the bottom. The last row forces $z=a+c$. The third gives
$a+c=0$ or $b+c=0$, so $c$ is one input. The second gives $c'=a+b+c$,
the other input. The first requires $c\le c'$. Even two zeros give a unique extension.
Allow arbitrary $z$ since $(a,b)=(4,3)$ gives $z=7$ even for $M=5$.

Run Batcher's bitonic sort~\cite{batcher} from the padded tour at time
zero. In group $h=1,\ldots,d$ copy for $d-h$ steps, then compare positions
differing in bit $j=h-1,\ldots,0$ successively. Each $2^h$-block merges
oppositely sorted halves upward for bit $h$ zero and downward otherwise.
Send $c$ where bit $j$ equals bit $h$. Bit $d$ is zero, so finish upward.

Rotate each position $i$ to $R^ti$ at time $t$, where $R$ sends bit $j$
to $j+1\bmod d$. At comparison time $t=hd-j$ the pair differs in the
physical low bit. Either output position is therefore a shift of
either input position. Copies use the same shift.

\paragraph{Realizing the reads.}
Give times $0,\ldots,d^2$ consecutive tags $\tau_t$ from a shift cycle
on $r=\lceil\log(d^2+1)\rceil$ bits starting at zero.
Choose $\alpha\in\F_P$ of degree $m$ and write $[i]=\sum_j i_j\alpha^j$
from low bits up. Use role $\gamma=0$ for ordinary words and $1$ for
helpers at the corresponding outputs. Take
\[
 x(t,i,\gamma)=\alpha^H+[R^t i]+\alpha^d[\tau_t]+\alpha^{d+r}\gamma,
 \qquad H=d+r+1,\qquad m>H+3 .
\]
Among the four output and helper sites translate by $1,\alpha^{d+r}$ or their sum.
For every other read from $x$ to $y$,
\[
 x=\alpha y+e,\qquad
 e\in(1+\alpha)\alpha^H+
 \operatorname{span}_{\F_2}\{1,\alpha^d,\alpha^{d+r}\}.
\]
Indeed $y$ has role zero. After shifting its position and tag, only
their low bits and the role need correction below the marker, including
spill bits. Tour tags are zero.

Thus $y=\alpha^{-1}e-\xi x$ for $\xi=\alpha^{-1}$ with eight possible
offsets. For the site set $X$ the four sets $\xi^j X$, $0\le j\le3$,
have distinct high bits $H+3-j$ after multiplication by $\alpha^3$.
The construction in \S\ref{affine} therefore needs at most $3+8+4=15$ maps and
$O(wd^2)$ sites including copies. Hence $\ell=O(Md^2)$.

It suffices that $\min\{k,\sqrt q,q-k\}\ge CMd^2$ for large absolute $C$.
Then $m>H+3$ since $H+3\le d+2\log d+O(1)$, and $P\ge4\ell$.
For $2\ell$ rows Lemma~\ref{padding} needs $k\ge\ell-1$, $q-k\ge\ell+1$.
Transfer each weight at $(x,y)$ to $(x,P_{\mathcal A}(x)y)$ and weight
forced zeros by one. The solutions are exactly one array and polynomial
per tour starting at one, hence one copy of each cycle monomial.
The first power of four above $AM^2d^5$ has $\D(q)\ge CMd^2$
for large $A$ since $\log q=O(d)$.
\end{proof}

\section{Choosing the rows of a table}\label{sec:det}
Write $q=p^h$ and $L=(s+2)\log(s+2)\log q$.
The following regimes illustrate how the choice of rows depends on the
field near the interpolation limit. In each row take $q$ sufficiently large
relative to $s$.
\begin{center}
\small
\begin{tabular}{@{}lll@{}}
\toprule
Field size $q$ & Degree cap $k$ & Row selection\\
\midrule
All prime powers & $\lfloor0.9q\rfloor$ & Deterministic (Theorem~\ref{high})\\
$p^h$, $h\ge2$ & $q-\lceil q^{1/3}\rceil$ & Deterministic (Corollary~\ref{cor:lift})\\
Primes & $q-\lceil q^{1/3}\rceil$ & Nonuniform (Proposition~\ref{pointwise})\\
\bottomrule
\end{tabular}
\end{center}
For the second row $L\le c q^{2/15}$ suffices for a small absolute $c$.
Deterministic selection over primes remains open at this gap.
\begin{theorem}[Deterministic extension of the degree range]\label{high}
For a sufficiently large absolute $C_1$, the conclusion of
Theorem~\ref{main} holds over every given $K$ for $s\ge2$ and $0\le k<q$
whenever
\[
               \min\{k,(q-k)/\sqrt q\}\ge C_1 L .
\]
\end{theorem}

\begin{theorem}[A characteristic-dependent bound]\label{thm:fixed}
Let $h\ge2$ and $d_h=p^{\lfloor(h-1)/2\rfloor}$.
For a sufficiently large absolute $C_2$, the conclusion of
Theorem~\ref{main} holds over every given $K$ for $s\ge2$ and $0\le k<q$
whenever
\[
               \min\{k,d_h,(q-k)/(hp)\}\ge C_2 L .
\]
\end{theorem}
Here $d_h=\sqrt q/p$ for even $h$ and $d_h=\sqrt{q/p}$ for odd $h$.
At $q=p^3$, $q-k=p^2$ the two theorems permit $L$ of order $\sqrt p$
and $p$, respectively.

\begin{proof}[Proof of Theorem~\ref{thm:fixed}]
For $k\le q/3$ apply Theorem~\ref{main} since $\sqrt q\ge d_h$.
This avoids losing a factor $p$ in the degree bound.
For $k>q/3$, Lemmas~\ref{universal} and~\ref{logic} give $N=O(s\log s)$.
Now $k/p>p^{h-1}/3\ge d_h/3$, so Lemma~\ref{lin:graph} applies.
Turn the program inputs into switches as in Theorem~\ref{main}.
\end{proof}
For one circuit take $L=(s+2)\log q$, using Theorem~\ref{single}
or omitting Lemma~\ref{universal}. Both bounds of Proposition~\ref{pointwise}
thus hold deterministically for fixed $p$ with constants depending on $p$,
since $h\le\log q$ and $d_h\ge\sqrt q/p$.

\subsection{Testing a discriminant on a difference set}

\begin{lemma}\label{signs}
Let $q$ be odd, $d\ge1$ an integer, $2d\le\sqrt q/100$ and
$M=\lceil16d\sqrt q\rceil$. In deterministic time $\poly(q)$ one can
choose $R\subseteq K$ with $M\le |R|<3M$ such that every nonzero
$\Delta\in K[X]$ of degree at most $d$ takes both a nonzero square
value and a nonsquare value on $R$, unless $\Delta=cU^2$ for some
$c\in K^\times$ and $U\in K[X]$.
\end{lemma}
\begin{proof}
Take $p^j\le M<p^{j+1}$ and $n=\lceil M/p^j\rceil\le p$.
Since $M\le0.08q+1<q$, choose a $j$-dimensional $\F_p$-subspace $W$
and $\omega\notin W$. Put $S=W+\{0,\omega,\ldots,(n-1)\omega\}$,
$R=S-S$. Counting cosets gives
$M\le t=|S|=np^j\le|R|\le(2n-1)p^j<3M$.

Unless $\Delta=cU^2$, perfectness gives a root $\alpha$ of odd
multiplicity over the algebraic closure. It keeps this multiplicity
in $\Delta(X)\Delta(X+a)$ except for at most $d$ shifts with
$\Delta(\alpha+a)=0$. Put $H=\chi\circ\Delta$ for the quadratic character
extended by zero. Outside these shifts $C(a)=\sum_{x\in K}H(x)H(x+a)$
has fewer than $q/2+4d\sqrt q$ positive terms by Lemma~\ref{scalar}.
At most $2d$ vanish, so $C(a)\le8d\sqrt q+2d\le10d\sqrt q$.

If a sign is missing on $R$, then for each $x\in S$ the terms
$H(x-y)$, $y\in S$, all have one sign apart from at most $d$ zeros.
Thus
\[
 t(t-d)^2\le\sum_{x\in K}\left(\sum_{y\in S}H(x-y)\right)^2
 =\sum_{y,z\in S} C(y-z)\le dtq+10d\sqrt q\,t^2 ,
\]
counting at most $t$ pairs per exceptional shift with $C(a)\le q$.
Since $t\ge16d\sqrt q$, division by $t^3$ gives
$(15/16)^2\le 1/(256d)+10/16$, impossible.
\end{proof}

\begin{proof}[\hypertarget{proof.high}{Proof} of Theorem~\ref{high}]
For $p=2,3$ take $C_1\ge3C_2$ in Theorem~\ref{thm:fixed}, using
$d_h\ge\sqrt q/p$, $\sqrt q\ge C_1L$ and $hp\le\sqrt q$ for large $q$.

For $p\ge5$ use the proof of Proposition~\ref{pointwise} with
$|T|+D_*=O(L)$, replacing the sample by $R$ of Lemma~\ref{signs}
for $d=2D_*$. Large $C_1$ ensures $D_*\le k$, $4D_*\le\sqrt q/100$
and $|T|+|R|\le C_1L\sqrt q\le q-k$.
Use \eqref{localpair} on $T\cup R$, comparisons on $T$ and
Lemma~\ref{padding}. For any program each passing quotient gives
$\Delta$ in \eqref{eq:discr} of degree at most $2D_*$ with only
square values on $R$, possibly zero. Hence $\Delta=cU_0^2$.
Since $\Delta(e)=1$, use $U_0/U_0(e)$ in Section~\ref{recover}.
\end{proof}

\subsection{Field sizes for decision, counting and projections}
Suppose $k\ge q^\kappa$, $q-k\ge q^\gamma$,
$\tau=\min\{\kappa,\gamma-1/2\}>0$.
Then $q^\tau\ge C_1L$ suffices for Theorem~\ref{high}.
Round $A((s+2)\log^2(s+2))^{1/\tau}$ up to a prime or power of a fixed
prime for large $A$, giving $q\le(s+2)^{1/\tau+o(1)}$.
For $\poly(q)$-time computable $k(q)$ try successive sizes with integer $C_1$.
Round logarithms up and square the inequality involving $\sqrt q$.
Under the stated power bounds a larger constant $A$ absorbs the rounding. Thus
the prime-field conclusions of Corollary~\ref{cor:decision} hold for such computable caps
if, for some fixed $0<\varepsilon<1/2$, we have
$q^\varepsilon\le k(q)\le q-q^{1/2+\varepsilon}$ for all sufficiently large primes $q$.

\begin{corollary}[Decision and counting near interpolation]\label{cor:fixed}
Fix a prime $p$. For $q=p^h$ suppose $0\le k(q)<q$ is computable
in $\poly(q)$ time and $\min\{k+1,q-k\}\ge q^\theta$ for some fixed
$\theta>0$ and all sufficiently large $q$. On explicit tables,
existence is NP-complete and counting is $\#\mathrm P$-complete under
the respective reductions of Corollary~\ref{cor:decision}. This
includes $q=2^h$ and $k=q-\lceil q^{1/3}\rceil$.
\end{corollary}
\begin{proof}
Take the first power $q$ of $p$ above $(s+2)^d$ and a fixed large cutoff,
with integer $d\ge4/\theta$. Then $q=\poly(s)$, $q^\theta\ge(s+2)^4$,
$\sqrt q\ge(s+2)^2$ and $h\le\log q$. Compute $k(q)$, apply
Theorem~\ref{thm:fixed} and use the verifier and membership arguments
of Corollary~\ref{cor:decision}.
\end{proof}

For fixed $p$ the upper bound of Proposition~\ref{nonneg}
is constructive given $K,s,k$.
At the first power above $(s+2)^{1/\alpha+\eta}$ for fixed $\eta>0$,
$\min\{k+1,q-k,\sqrt q\}=s^{1+\alpha\eta+o(1)}$ dominates $hpL$
and $d_h\ge\sqrt q/p$.

\subsection{Reading two inputs over a subfield}\label{subfield}
Lemma~\ref{transfer} reads a few neighbors per site. With quadratically
many auxiliary rows we can prescribe the entire matrix.

\begin{lemma}[Two readings over a subfield]\label{sec:all}
Let $F=\F_P\subset K=\F_{P^r}$, $r\ge2$, and $X\subset F$ have
$n\ge1$ elements. Put $\ell=rn^2\le P$. For every $M\in F^{X\times X}$
there are lists at $\ell+2n^2$ addresses such that each $a\in F^X$
gives exactly one fitting polynomial of degree below $\ell$, with
no other solutions. At the sites in $X$ the symbols have linear
coordinates $(a_x,(Ma)_x)$ in a fixed two-dimensional $F$-subspace
of $K$. When $r=2$, each auxiliary row imposes one nonzero homogeneous
$F$-linear condition. Construction and both maps take time $\poly(|K|)$.
\end{lemma}
\begin{proof}
Use \eqref{interp} with $\ell$-sets $A\subset F$ containing $X$ and
$B$ made of $n^2$ full orbits of $\sigma z=z^P$. Require
$Z(A)\subset F+\beta_0 F$ for $\beta_0\in K\setminus F$. This gives
$Z=g+\beta_0 f$ with $f,g\in F[z]$ by interpolation.
Impose $f=0$ on $A\setminus X$. At each $x\in X$ read
$a_x=f(x)/P_A'(x)$ and $c_x=g(x)/P_B(x)$. These coordinates depend
on $x$, but all the symbols lie in the same plane $F+\beta_0 F$.

\emph{One matrix direction per orbit.}
In \eqref{interp} a term $f(t)$ in $g(w)$ contributes
the nonzero scalar $P_A(t)/P_B'(w)$ times
\[
           D(w,t)_{xy}=1/((x-w)(t-y)).
\]
Choose $n^2$ orbits for which the matrices $D(w,w^P)$ are independent over $K$.
A nonzero $K$-linear form annihilating the preceding choices, applied to this
matrix and multiplied by $P_X(w)P_X(w^P)$, gives a nonzero polynomial
in $w$ of degree at most $(P+1)(n-1)$. Indeed the polynomials
$P_X(z)/(z-x)$ form a basis by evaluation on $X$
and the exponents
$i+Pj$ for $0\le i,j<n\le P$ are distinct. At most
$\sum_{i=1}^{\lfloor r/2\rfloor}P^i\le P^{r-1}$ elements lie in
shorter orbits. Roots and used orbits exclude at most
$(P+1)(n-1)+\ell-r<P(P-1)$ elements as $2n\le\ell\le P$.

\emph{Two tests per orbit.}
Put $t=\sigma w$, $\Delta=\beta_0-\sigma\beta_0$, $\tau=\Tr_{K/F}$.
Choose $\tau(\gamma)=1$, possible since the trace polynomial is
nonzero of degree below $|K|$. Use a common $u\in K^\times$ and
one $\lambda_t\in F$ per orbit. Require
\[
 Z(t)\in Fu,\qquad
 \tau((\gamma+\lambda_t\Delta)\,\sigma Z(w)/u)=0 .
\]
Since $\sigma Z(w)=Z(t)-\Delta f(t)$ and $\tau(\Delta)=0$, this fixes
$Z(t)=u\tau((\gamma+\lambda_t\Delta)\Delta f(t)/u)$.
Thus $g(t)$ is fixed and determines $g$ on the orbit by conjugation.
Its interpolant over $B$ has coefficients in $F$ by uniqueness.

\emph{Independence.}
With $H=\Delta^2 f(t)$, the change per unit of $\lambda_t$ at
$t_i=\sigma^i t$ is
\[
 \delta g(t_i)=u^{P^i}\tau(H/u)
     =\sum_{j=0}^{r-1}u^{P^i-P^j}\sigma^j H .
\]
Put $v=1/u$ and multiply each column of matrix changes by $v^e$,
where $e=P^{r-1}-1$. The exponents $e-P^i+P^j$ lie in $[0,2e]$.
Only $(i,j)=(r-1,0)$ gives zero. Since $t_{r-1}=w$, this term contributes
$\Delta^2 f(t)$ to the scaled change at $w$. Thus at $v=0$ the polynomial
columns are nonzero multiples of the independent matrices $D(w,t)$.
Their determinant is a nonzero polynomial of degree at most
$2en^2\le P^r-P<|K|-1$. Find $v\in K^\times$ with nonzero determinant by enumeration.
Set $u=1/v$ and remove the scaling. The unscaled changes have
entries in $F$ since $g$ and $P_B$ have coefficients in $F$.
Subtract the matrix at zero settings from $M$ and solve for the $\lambda_t$ over $F$.
This uses linear algebra and enumeration in $K$.
\end{proof}

\paragraph{Application to circuits.}
A table over $F=\F_P\subset K$ at cap $k_0<P$ lifts whenever $k\ge k_0$
and $q-k\ge P-k_0$. Retain $F$ in Lemma~\ref{padding}. Every quotient
takes values in $F$ on $F$, so its coefficients lie there by interpolation.

Write $q=P^r$, $r\ge2$. Put one site per node, padding
to $n=s$ nodes with constants for one circuit.
Lemma~\ref{sec:all} gives arbitrary linear second readings with
$rn^2+2n^2$ tests below degree $rn^2$. Including Lemma~\ref{padding},
it suffices that
\begin{equation}\label{matrix}
        P\ge rn^2,\qquad k\ge rn^2-1,\qquad q-k\ge 2n^2+1.
\end{equation}
Here $P\ge rn^2\ge8$. Store the node bits in the first readings.
For a binary gate read
$a_y+\alpha a_z$ with $\alpha\in F\setminus\{0,1,-1\}$ to distinguish
both bits. Read the argument for unary gates and zero for inputs and
constants. Check truth tables and require output one. If the output is an input, give labels $0$ and $1$ at this site the
pairs $(0,1)$ and $(1,0)$, respectively. The corresponding row of $M$
is zero, so the second reading must vanish. This rules out $(0,1)$. Topological evaluation and the matrix bijection
give exactly one polynomial per accepting input and no others.

For all settings use Lemma~\ref{universal} with
$n=O(s\log s)$ and program inputs as singleton switches.
On squares take $r=2$, $P=\sqrt q$.

\subsection{Packing over an odd subfield}\label{odd-layout}
Let $q=p^{2a}$ for an odd prime $p$ and $a\in\{1,2\}$.
A fixed circuit of size at most $s$ has a table with one symbol per
input label if $\min\{\sqrt q,k,q-k\}\ge Cs$. With $Cs\log_2 s$
instead, a universal table exists with singleton data and switch labels.
The bijection and time bounds of Theorems~\ref{single} and~\ref{main} apply.

\begin{proof}
Hardwire the controls of Section~\ref{placement}. Use its four-position
blocks, $w=2^d$ root blocks and $R=64$. In $F=\F_{p^a}$ encode the block
word $v$ and level residue $t$ together. With first bit $u$ of weight $w/2$,
the children are $2v-wu+j$ for $j=0,1$.

\paragraph{One carry.}
Set $b=\lceil d/a\rceil$, $H=2^b$, $T=w/H$.
Write $v=v_0+Hv_1$ with $0\le v_0<H$, $0\le v_1<T$.
Take $\theta=0$ for $a=1$ (then $T=1$), $\theta\in F\setminus\F_p$
for $a=2$. Use $x=B+v_0+Ht+\theta v_1$ with $B=2RH$.
Since $H^a\le2w$, increasing $C$ gives $p\ge2^{b+32}$, so these
addresses are distinct. With $\kappa=\lfloor(2v_0+j)/H\rfloor$ and
$t'=(t+1)\bmod R$, the child digits are $2v_0+j-H\kappa$ and
$2v_1+\kappa-Tu$. Its address is $2x+e$ with $O(1)$ offsets
\[
 e=-B+H(t'-2t-\kappa)+j+\theta(\kappa-Tu).
\]
Reflect data blocks $x$ to private input sites $3B-1-x$.
Constant coordinates lie in $[B,2B)$, blocks in the first half and
inputs in the second. Multiples of this interval by $1,-2,4,-8$
are disjoint modulo $p>32B$. Thus \S\ref{affine} with
$\xi=-2$ reads both children.

With $L_0=1+\lfloor d/R\rfloor$, weight the two $8L_0$-bit child strings
and optional input by $1,2^{8L_0},2^{16L_0}$. No carry or reduction
interferes since $16L_0+1\le b+32$. The block tests are unchanged,
with $(0,0),(1,0)$ at free inputs. Even with copies, $O(s)$ sites and
$O(1)$ maps give $\ell=O(s)$ and $\sqrt q\ge4\ell$.
For $2\ell$ rows Lemma~\ref{padding} needs $k\ge\ell-1$, $q-k\ge\ell+1$.
Applying this to $V_s(\sigma,x)$ of Lemma~\ref{universal} gives
$\ell=O(s\log s)$. Fixing the program symbols to any $\sigma$ leaves
exactly the polynomials for accepting pairs $(\sigma,x)$.
\end{proof}

For $a=1$ choose $p$ just above a large multiple of $s\sqrt{\log s}$
or $s\log^{3/2}s$ respectively, within a factor two by Bertrand.
At $k=\D(p^2)$ this attains the first and third orders of
Theorem~\ref{opt}, with lower bounds valid over every field.

\subsection{A bound for every nonprime field}\label{nonprime}
If $p$ is too small for \eqref{matrix}, it bounds the cost of trace checks.
\begin{corollary}[Deterministic tables over nonprime fields]\label{cor:lift}
Let $q=p^h$ with $h\ge2$. For a sufficiently large absolute $C$,
the conclusion of Theorem~\ref{main} holds if
\[
           \min\{k,q^{1/3}\}\ge CL,\qquad
           q-k\ge CL\min\{L^2,q^{1/3}\}.
\]
Inside the last minimum one may replace $q^{1/3}$ by $q^{1/5}$ if
$h\ne3$ or $L\le c_0q^{1/6}$ for a sufficiently small absolute $c_0$.
For a single circuit the same conditions with $L=(s+2)\log_2 q$
suffice for the conclusion of Theorem~\ref{single}.
\end{corollary}
\begin{proof}
Take $n=O(L/\log q)$ as above. For $k\le q/3$ apply
Theorem~\ref{main} or~\ref{single}. Otherwise $k\ge hn^2$ for large $C$.
For $h=2,4$ apply Section~\ref{odd-layout}, since
$\sqrt q,k,q-k\ge CL$ and the size condition excludes $p=2$ here.

For $h=3$ or $h\ge5$ we have $d_h\ge q^{1/3}$.
Put $Q_*=q^{1/3}$ for $h=3$ and $Q_*=q^{1/5}$ otherwise.
If $p\ge hn^2$, use \eqref{matrix} with $P=p$, $r=h$, since
$n^2\le p/h\le Q_*$ and $n^2=O(L^2)$.
Otherwise $hp<h^2n^2=O(L^2)$ and $hp\le6Q_*$ since
$h\,2^{1-h/5}\le6$ for $h\ge5$. Apply Theorem~\ref{thm:fixed}.
For $h=3$, $L\le c_0q^{1/6}$ gives $p\ge3n^2$ and $q^{1/5}\ge L$,
so \eqref{matrix} works even with the smaller gap.
\end{proof}

For $s=\lfloor q^{3/10}\rfloor$, $q-k=\lceil q^{2/3}\rceil$,
$Lq^{1/3}=o(q^{2/3})$ although $L^3$ exceeds the gap.
The trace test suffices for cubes. On squares and fourth powers $n^2$
can exceed $\sqrt q$, motivating the linear layout.

For the second row of the table in Appendix~\ref{sec:det}, take $L\le c q^{2/15}$.
Since $2/15<1/6$, the refinement in Corollary~\ref{cor:lift} applies even for $h=3$.
Thus $CLq^{1/5}\le q^{1/3}\le q-k$ for small enough $c$.
\subsection{Limits on lists and placement}\label{sec:limits}
\paragraph{Lists inside $K$.}
For $p\ge5$ compute the unscaled lists of Section~\ref{recover} using
the Dickson polynomial $D_3(t,1)=t^3-3t$
\cite[\S4]{chou}.
With $n(z)=\#\{t\in K:D_3(t,1)=z\}$,
\[
 \eqset=\{z:n(z)\ge2\},\qquad \neset=\{z:n(z)=0\}.
\]
Indeed for $z=\J(g)\in K$, $z\ne\pm2$, Frobenius fixes or exchanges
the distinct roots $g,g^{-1}$ of $Y^2-zY+1$. Thus $g$ lies in exactly
one of the groups of orders $q\pm1$ in $\F_{q^2}^\times$.
In that group $v^3=g$ gives $t=\J(v)$ counted by $n(z)$ since
$D_3(\J(v),1)=\J(v^3)$. Conversely exactly one inverse lift of each
$t$ cubes to $g$, and Frobenius acts on it as on $g$.
For $g\notin\Gamma$, $n(z)=1$ by bijective cubing. In $\Gamma$ it is
three for cubes and zero otherwise. At $z=\pm2$, $g=\pm1$ is a cube
and $t^3-3t\mp2=(t\mp2)(t\pm1)^2$ gives two roots.
Pairing inverses in $\Gamma$ of order $m_0$ gives $|\eqset|=m_0/6+1$ and
$|\neset|=m_0/3$.

\paragraph{Even the exact comparison values can agree.}
Take $q=31$, $c=2$ as in \S\ref{arrays}. Use $H_A=H$ from \S\ref{recover} and $\gamma=e=3$.
Consecutive edges of $T=(3,15,10)$ share first a left and then a right endpoint.
Put $H_D=-(X^3-12X+8)$, $W=H_AH_D$. The columns of $H_A,H_D$ are
$(0,0,1),(0,2,2)$. With pins $(0,1)$, two of the four all-unequal
colorings have differences $(1,1,\pm1)$ and last left color $0$ or $2$.
Moving one copy of $H_A$ changes its digit $\delta(10)-\delta(15)$ from
$0$ to $1$, the pair $(3W,W/3)$ to $(3H_AW,H_D/3)$ and the sum on $T$
from $(24,1,28)$ to $(24,23,24)$. At $15$ the normalized pair changes
from $\{3,21\}$ to $\{12,13\}$ despite the same difference.

To the second sum add $P_T(X)(4-2X^5-7X^6)$, obtaining $\widetilde Z$.
Both have degree at most nine, below $q/3$ but outside Lemma~\ref{scalar}. Here $\D(31)=1$.
They agree on $T$ and direct substitution gives
$(\widetilde Z/W)(\F_{31})=\good\setminus\{1\}$.
Yet at $5$ we have $W=1$ and $\widetilde Z+2W$ has a simple zero
with derivative $-1$. Thus the discriminant also has a simple zero.

\paragraph{Other row widths.}
Two independent uniform draws from $A>0$ fitting polynomials agree at $x$
with probability at least $1/|S_x|$ by Cauchy--Schwarz, and distinct
draws agree at most $k$ times. Thus $\sum_x 1/|S_x|\le k+(q-k)/A$.
For OR on $n$ bits with $A=2^n-1$, $k=\D(q)$ and $q=\poly(n)$, at most
$H(k+o(1))$ rows have width at most $H$, hence $o(q)$ for
$H=o(\sqrt{q\log q})$.

\paragraph{Universal tables near interpolation.}
For $s\ge3$ program equality of two $j$-bit words, $j=\lfloor(s+1)/4\rfloor$,
using $2j$ inputs, $j$ comparisons and $j-1$ ANDs.
Read the first word first. By Appendix~\ref{discussion} equal states
then allow suffix exchange, forcing equal words across solutions.
Hence $2^j$ equal pairs with unused bits zero require $q^{q-k-1}\ge2^j$.

Without switch coverage in Theorem~\ref{sharp}, even $k=q-2$ suffices.
Assign the $s$ data and $b$ program bits of Lemma~\ref{universal}
distinct binary basis vectors of $\F_{2^{s+b}}$, using zero or the vector
at each row. List sums for accepting pairs in one extra row and fix
all others to zero. The sum rule of Appendix~\ref{discussion} forces
that symbol, which identifies the pair, giving the required bijection
for every setting. Here $q=2^{\Theta(s\log s)}$ by $b\ge\log M$
in \eqref{eq:cost}.

\paragraph{Placement by minors.}
For $q\le N^A$ with fixed $A$ and all $c$ there are only polynomially
many orbit graphs up to isomorphism. Per graph, a connected $m$-edge
subgraph with edges marked to keep or contract has $q\,2^{O(m)}$
possible descriptions. Traverse each edge twice from a chosen start
with at most three address choices per step, even for parallel edges.

Yet a fixed even $n$-cycle plus one of $(n-1)!!$ perfect matchings
gives $2^{\Omega(n\log n)}$ nonisomorphic cubic multigraphs.
Each graph has at most $n3^n$ ordered Hamiltonian cycles, each fixing
the matching. Even Lemma~\ref{logic} produces graphs of size $N=\Theta(n)$
with these minors. Use one input per vertex, NAND per edge and an AND
tree. Keep the path $x,d,b,y$ of each NAND, with private internal vertices.
Thus some such graphs need $\Omega(N\log N)$ addresses by this placement.

\subsection{One extra degree in the linear encoding}\label{sec:jump}
This explains the count in \S\ref{app:estimate}. In Lemma~\ref{additive},
write $Z_v$ for the encoding \eqref{addstore} of $v\in V^u$ before
restricting the readings. Recall that $M$ has degree $b$ and $C=M$ on $T$.

With the same lists at cap $k+1$, the forced zeros leave $\deg Z\le D_*+1$.
To cancel any extra coefficient subtract
$A_a=a^p M^{p-1}-a C^{p-1}$, whose coefficient at degree $D_*+1$ is $-a$.
It passes every trace check by taking $G=aM$ and shifts the readings
by $\ell(a)\mathbf1\in V^u$. After subtraction the retained checks force
all trace tests at the lower cap. The readings may have changed, so apply
Lemma~\ref{additive} to the difference without restricting them. For each allowed $v$ the quotients are exactly
\[
 Z_{v-\ell(a)\mathbf1}+A_a,\qquad a\in K.
\]
The extra
coefficient distinguishes all $q$ choices, also after restoring forced
zeros. For $a\in\F_p$ the shift and $A_a|_T$ both vanish, so at least
$p$ choices agree on every symbol of $T$.

\Needspace{20\baselineskip}
\section{A grid of lines over a subfield}\label{grids}
In fixed characteristic this grid and Lemma~\ref{padding} prove
Corollaries~\ref{cor:decision} and~\ref{cor:vnp} independently of routing,
traces or two readings. The extensions may miss \eqref{window}.

\begin{theorem}[A grid of lines]\label{both}
Let $s\ge2$ and let $\mathcal C$ be a Boolean circuit with at most
$s$ inputs and gates in total, each gate of fan-in at most two.
Let $P$ be a prime power, $r\ge2$ an integer, $q=P^{2r}$ and $K=\F_q$.
If
\[
         P>8(s-1),\qquad k\ge P(s-1),\qquad q-k\ge2sP-s^2+1,
\]
there is a table whose fitting polynomials of degree at most $k$
correspond bijectively to the accepting inputs of $\mathcal C$.
Each input bit has its own address with two allowed symbols, one per bit
value. Construction and both directions take deterministic time
polynomial in $q$, given a polynomial basis for $K$ over its prime field.
\end{theorem}

\begin{proof}[Proof of Theorem~\ref{both}]
Pad to $s$ nodes with constants. Grid row $i$ holds node bit $b_i$.
Column $j$ holds a legal triple $t_j$ of arguments and result, with
unused arguments zero, either result for inputs and truth tables for
gates. At $(i,j)$ compare $b_i$ with every entry referring to $i$,
including the result for $i=j$. Dots mark comparisons for NAND on $(1,0)$.
\begin{center}
\begin{tikzpicture}[x=1cm,y=1cm,font=\small]
\foreach \x in {2.4,6.1,9.8}{
 \draw[gold,thick] (\x,-.32)--(\x,1.73);
}
\foreach \x/\j/\t in {2.4/1/{0,0,1},6.1/2/{0,0,0},9.8/3/{1,0,1}}{
 \node[text=gold] at (\x,2.05) {$t_{\j}=(\t)$};
}
\foreach \y/\i/\b in {1.36/1/1,.68/2/0,0/3/1}{
 \draw[teal,thick] (.6,\y)--(11.6,\y);
 \node[anchor=east,text=teal] at (.5,\y) {$b_{\i}=\b$};
}
\foreach \x/\y in {2.4/1.36,6.1/.68,9.8/1.36,9.8/.68,9.8/0}{
 \fill[white] (\x,\y) circle[radius=3.9pt];
 \fill[ink] (\x,\y) circle[radius=2.8pt];
}
\end{tikzpicture}
\end{center}
Require output $b_o=1$ at one $(o,j)$ with $j\ne o$, leaving both
symbols available on each input diagonal. Topological evaluation gives
exactly one grid per accepting input.

\subsection{Lines in a quadratic extension}\label{grid}
Take $F=\F_P\subset L=\F_{P^2}\subset K$, $\omega\in L\setminus F$,
$\gamma\in K\setminus L$. Identify $x=A+\omega B\in L$ with $(A,B)\in F^2$.
Choose $s$ distinct $A_i$ and $s$ distinct $B_j$ for rows and columns.

At cap $D=P(s-1)$ require $Z(x)\in F+\gamma F$ on $L$.
In an $L$-basis starting with $1,\gamma$ this gives $Z=U+\gamma V$,
since further components vanish at $P^2>D$ points.
Both $U,V\in L[X]$ take values in $F$ there. Restrict $U$ on $A=A_i$
to bits and $V$ on $B=B_j$ to legal records, encoding the eight triples
distinctly in $F$. Each binary gate permits four records, one per argument
pair, other nodes at most two. At intersections check the grid conditions.
Each input bit fixes its entire diagonal symbol.

\paragraph{Constancy.}
Write either component $W(X)=H(X,X^P)$ with individual degrees below $P$.
Distinct powers $i+Pj<P^2$ make $H$ unique even from values on $L$.
For $x\in L$, $W(x)=W(x)^P=\bar H(x^P,x)$ where the bar takes coefficient
$P$th powers. Thus $H(X,Y)=\bar H(Y,X)$. The cap gives $\deg_Y H\le s-1$
and symmetry gives $\deg_X H\le s-1$.
On $x=a+bt$, $t\in F$, both $x,x^P$ are affine in $t$, giving degree
at most $2(s-1)$. With at most four values, one occurs at least
$P/4>2(s-1)$ times, forcing constancy. Hence we recover a valid grid.

\paragraph{Reconstruction.}
Interpolate $u,v\in F[X]$ below degree $s$ through the bits at $A_i$
and record codes at $B_j$. Put
\[
 U(X)=u\left(\frac{\omega^P X-\omega X^P}{\omega^P-\omega}\right),
 \qquad
 V(X)=v\left(\frac{X^P-X}{\omega^P-\omega}\right).
\]
The arguments recover $A,B$ on $L$. Each component has degree at most
$D$ and is determined by $sP>D$ points on its lines.

\paragraph{Retained rows.}
Keep the $2sP-s^2$ points on the lines, already forcing further
components to vanish. For each $x\in L$ the same linear functional on $2(D+1)$ scalars
tests $W(x)\in F$ for $W=U,V$ by taking the $\omega$-coordinate.
Any $D+1$ tests are independent by prescribing those coordinates and
interpolating over $L$. Extend $D+1$ tests on the lines to a basis of
all tests on $L$, adding at most $D+1$ rows shared by both components.
Thus $2sP-s^2+D+1\le q-k+D$ rows suffice for Lemma~\ref{padding}.
Undo padding and read input diagonals to invert. Enumeration, interpolation
and linear algebra cost $\poly(q)$.
\end{proof}

Weight input diagonal symbols by $Y_{i,b}$ for bit $b$, other allowed
cells by one and forbidden cells by zero. This gives \eqref{eq:identity}
over any commutative semiring with one cell per variable.

\paragraph{Fixed characteristic.}
For fixed prime $p$ take $r=2$, $P$ a power of $p$ of order
$s\sqrt{\log(s+2)}$ with large constant. Then $P>4(s-1)\sqrt{\log P}$
gives $4D^2\log q<q$. Thus $q=O_p(s^4\log^2(s+2))$ suffices for
$\D(q)\le k\le q/3$.

For fixed $0<\theta<1$ take $r=\lceil1/\theta\rceil$ and the least
power $P$ of $p$ above $8(s-1)$. Then $q^\theta\ge P^2>\max\{D,2sP\}$,
so $\min\{k+1,q-k\}\ge q^\theta$ suffices. Both choices allow a fixed
lower cutoff on $q$ and $q-k\ge P^2$, so retain all of $L$.
Use the verifier of Corollary~\ref{cor:decision} or the first-return
test of Corollary~\ref{cor:vnp}, taking source index $t=q$.

\paragraph{Other squares.}
With $n=s$ and extension degree two, \eqref{matrix} gives a bijection
with singleton labels and the same time bound on any square with
$\sqrt q\ge2s^2$, $k\ge2s^2-1$, $q-k\ge2s^2+1$.
These follow from Theorem~\ref{both}'s bounds since $P>8(s-1)$, $s\ge2$,
or from $q=P^{2r}$, $r\ge3$, $P\ge3(s+1)^2$, $k\ge2s^2+2s-2$ and
$q-k\ge3s^2+3s-2$.

\clearpage
\phantomsection\addcontentsline{toc}{part}{References}
\fancyhead[R]{\footnotesize\itshape References}
\begingroup
\small\raggedright\setlength{\parskip}{0pt}

\endgroup

\begin{thebibliography}{99}
\setlength{\itemsep}{0pt}\setlength{\parsep}{0pt}
\bibitem{andreev} A. E. Andreev.
A method for obtaining lower bounds on the complexity of individual
monotone functions. \emph{Dokl. Akad. Nauk SSSR} \textbf{282}
(1985), 1033--1037.
\href{https://www.mathnet.ru/eng/dan9107}{Math-Net.Ru, dan9107}.
\bibitem{ab} N. Alon and R. B. Boppana.
The monotone circuit complexity of Boolean functions.
\emph{Combinatorica} \textbf{7} (1987), 1--22.
\href{https://doi.org/10.1007/BF02579196}{DOI}.
\bibitem{potukuchi} A. Potukuchi.
On the $\mathrm{AC}^0[\oplus]$ complexity of Andreev's problem.
In \emph{FSTTCS 2019}, LIPIcs \textbf{150}, 25:1--25:14.
\href{https://doi.org/10.4230/LIPIcs.FSTTCS.2019.25}{DOI}.
\bibitem{johnson} D. S. Johnson.
The NP-completeness column: an ongoing guide (column 17).
\emph{J. Algorithms} \textbf{7} (1986), 289--305, \S2, \emph{Andreev's Problem}.
\href{https://doi.org/10.1016/0196-6774(86)90011-8}{DOI}.
\bibitem{johnson05} D. S. Johnson.
The NP-completeness column (column 24).
\emph{ACM Trans. Algorithms} \textbf{1} (2005), 160--176.
\href{https://doi.org/10.1145/1077464.1077476}{DOI}.
\bibitem{jukna} S. P. Jukna.
Lower bounds on communication complexity.
\emph{Mathematical Logics and Its Applications} \textbf{5} (1987),
22--31. \href{https://web.vu.lt/mif/s.jukna/ftp/mla.pdf}{Author's reprint}.
\bibitem{grs} O. Goldreich, R. Rubinfeld, and M. Sudan.
Learning polynomials with queries: the highly noisy case.
\emph{SIAM J. Discrete Math.} \textbf{13} (2000), 535--570.
\href{https://doi.org/10.1137/S0895480198344540}{DOI}.
\bibitem{gv} V. Guruswami and A. Vardy. Maximum-likelihood decoding of Reed--Solomon codes is NP-hard.
\emph{IEEE Trans. Inform. Theory} \textbf{51} (2005), 2249--2256.
\href{https://doi.org/10.1109/TIT.2005.850102}{DOI}.
\bibitem{ggg} V. Gandikota, B. Ghazi, and E. Grigorescu. NP-hardness of Reed--Solomon decoding and the Prouhet--Tarry--Escott problem.
\emph{FOCS} (2016), 760--769. \href{https://doi.org/10.1109/FOCS.2016.86}{DOI}.
\bibitem{wz} D. Wan and J. Zhang. NP-hardness of bounded distance decoding for Reed--Solomon codes (2026).
\href{https://arxiv.org/abs/2609.29120}{arXiv:2609.29120}.
\bibitem{kss} N. Kayal, C. Saha, and R. Saptharishi.
A super-polynomial lower bound for regular arithmetic formulas.
\emph{STOC} (2014), 146--153.
\href{https://doi.org/10.1145/2591796.2591847}{DOI}.
\bibitem{bds} O. Baraskar, A. Dewan, and C. Saha. Testing equivalence to design polynomials.
\emph{STACS 2024}, LIPIcs \textbf{289}, 9:1--9:22.
\href{https://doi.org/10.4230/LIPIcs.STACS.2024.9}{DOI}.
\bibitem{gupta} N. Gupta and C. Saha. On the symmetries of and equivalence test for design polynomials. \emph{MFCS 2019}, LIPIcs \textbf{138}, 53:1--53:16.
\href{https://doi.org/10.4230/LIPIcs.MFCS.2019.53}{DOI}.
\bibitem{wact} WACT. \emph{Some Accessible Open Problems} (2016).
\href{https://www.cs.tau.ac.il/~shpilka/wact2016/concreteOpenProblems/openprobs.pdf}{Problem list}.
\bibitem{dewan} A. Dewan. Testing equivalence to the Hamiltonian cycle polynomial.
\emph{MFCS 2026}, LIPIcs \textbf{386}, 90:1--90:17.
\href{https://doi.org/10.4230/LIPIcs.MFCS.2026.90}{DOI}.
\bibitem{valiant} L. G. Valiant. Completeness classes in algebra.
\emph{STOC} (1979), 249--261.
\href{https://doi.org/10.1145/800135.804419}{DOI}.
\bibitem{batcher} K. E. Batcher. Sorting networks and their applications.
\emph{AFIPS Spring Joint Computer Conference} \textbf{32} (1968), 307--314.
\href{https://doi.org/10.1145/1468075.1468121}{DOI}.
\bibitem{guptaLong} N. Gupta and C. Saha. On the symmetries of and equivalence test for design polynomials. \emph{ECCC} TR18-164, revision 1 (2019).
\href{https://eccc.weizmann.ac.il/report/2018/164/revision/1/download/\#page=19}{Observation B.2, p.~19}.
\bibitem{bs} A. Bogdanov and M. Safra.
Hardness amplification for errorless heuristics.
\emph{ECCC} TR07-102 (2007).
\href{https://eccc.weizmann.ac.il/report/2007/102/}{Report}.
\bibitem{uc} L. G. Valiant. Universal circuits (preliminary report).
\emph{STOC} (1976), 196--203.
\href{https://doi.org/10.1145/800113.803649}{DOI}.
\bibitem{routing} S. Burckel, E. Gioan, and E. Thom\'e.
Computation with no memory, and rearrangeable multicast networks.
\emph{Discrete Math. Theor. Comput. Sci.} \textbf{16}(1) (2014), 121--142.
\href{https://doi.org/10.46298/dmtcs.638}{DOI}.
\bibitem{smolensky} R. Smolensky.
Algebraic methods in the theory of lower bounds for Boolean circuit complexity.
\emph{STOC} (1987), 77--82.
\href{https://doi.org/10.1145/28395.28404}{DOI}.
\bibitem{wolf} J. K. Wolf. Efficient maximum likelihood decoding of linear block codes using a trellis.
\emph{IEEE Trans. Inform. Theory} \textbf{24} (1978), 76--80.
\href{https://doi.org/10.1109/TIT.1978.1055821}{DOI}.
\bibitem{kpr} B. Komarath, A. Pandey, and C. S. Rahul.
Graph homomorphism polynomials: algorithms and complexity (2020).
\href{https://arxiv.org/abs/2011.04778}{arXiv:2011.04778}.
\bibitem{stepanov} S. A. Stepanov.
On the number of points of a hyperelliptic curve over a finite prime field.
\emph{Math. USSR-Izv.} \textbf{3} (1969), 1103--1114.
\href{https://www.mathnet.ru/eng/im2197}{Math-Net.Ru, im2197}.
\bibitem{koppartyNotes} S. Kopparty.
\emph{The Weil bounds}. Topics in Finite Fields, Rutgers University,
Fall 2013, revised February 2017.
\href{https://www.math.toronto.edu/swastik/courses/rutgers/finitefields-F13/weil.pdf}{Lecture notes}.
\bibitem{chou} W.-S. Chou, J. Gomez-Calderon, G. L. Mullen, D. Panario, and D. Thomson.
Subfield value sets of polynomials over finite fields.
\emph{Funct. Approx. Comment. Math.} \textbf{48} (2013), 147--165.
\href{https://doi.org/10.7169/facm/2013.48.1.12}{DOI}.
\bibitem{switches} M. Y. Alhassan, D. G\"unther, \'A. Kiss, and T. Schneider.
Efficient and scalable universal circuits. \emph{J. Cryptol.} \textbf{33} (2020), 1216--1271.
\href{https://doi.org/10.1007/s00145-020-09346-z}{DOI}.
\end{thebibliography}
\end{document}